\documentclass{IEEEoj}

\usepackage{amsmath,amsfonts,amssymb}
\usepackage{graphicx,color}
\usepackage{cite}
\usepackage{algorithm}
\usepackage{algorithmic}
\usepackage{tikz}
\usepackage{booktabs}
\usepackage{threeparttable}
\usepackage{tabularx}
\usepackage{textcomp}
\usepackage{etoolbox}
\usepackage{optidef}
\usetikzlibrary{arrows.meta, positioning}
\usepackage[caption=false,font=footnotesize]{subfig}
\usepackage{placeins}
\newtheorem{proposition}{Proposition}
\newtheorem{lemma}{Lemma}

\AtBeginDocument{\definecolor{ojcolor}{cmyk}{0.93,0.59,0.15,0.02}}
\usepackage{arxiv-preprint}

\begin{document}

\title{Cloud-Aware RIS-Assisted Coordinated FSO-RF Satellite Connectivity: Feasibility and Network Optimization}

\author{Yishan~Tan\IEEEauthorrefmark{1} \IEEEmembership{(Student Member, IEEE)},
Sheikh~Salman~Hassan\IEEEauthorrefmark{2} \IEEEmembership{(Member, IEEE)},
and Majid~Safari\IEEEauthorrefmark{1} \IEEEmembership{(Senior Member, IEEE)}}
\affil{School of Engineering, Institute for Imaging, Data and Communications, The University of Edinburgh, Edinburgh EH9 3FG, U.K. (e-mail: y.tan-24@sms.ed.ac.uk; majid.safari@ed.ac.uk)}
\affil{School of Engineering, Computing and Mathematics (ECM), Oxford Brookes University, Oxford, OX3 0BP, United Kingdom (e-mail: s.hassan@brookes.ac.uk)}
\corresp{CORRESPONDING AUTHOR: Majid Safari (e-mail: majid.safari@ed.ac.uk).}
\authornote{This work was supported by the UK Engineering and Physical Sciences Research Council (EPSRC) projects EP/X04047X/2 and EP/Y037243/1.
A preliminary version of part of this work appeared in~\cite{11443123}.}
\markboth{Cloud-Aware RIS-Assisted Coordinated FSO-RF Satellite Connectivity}{Tan \textit{et al.}}

\begin{abstract}
Cloud-induced attenuation can substantially reduce the capacity of
free-space optical (FSO) backhaul in satellite--air--ground (SAG)
networks. Consequently, limited backhaul capacity can constrain
end-to-end service delivery even when the terrestrial access links
can support the required user rates. We investigate a cloud-aware
integrated SAG network that coordinates a primary FSO-backhauled
sub-6 GHz terrestrial access path with complementary direct
Ka-band satellite access. The optical backhaul comprises a direct
satellite--gateway route and multiple reflected routes via
reconfigurable intelligent surfaces (RISs) mounted on high-altitude
platforms (HAPs). Route selection accounts for satellite visibility
and cloud-induced attenuation. We develop a Quality-of-Service
(QoS)-Aware Resource Optimization (QARO) framework that first
maximizes the number of users admitted through the primary path
and then, with that admission set fixed, the number admitted
through the complementary path among the remaining eligible users.
The admission procedure exploits channel-gain dominance to
simplify the search for feasible user sets. With both admission
sets fixed, bandwidth and transmit power are jointly optimized
to maximize aggregate delivered throughput subject to resource
budgets, minimum-rate requirements, and the primary-path backhaul
constraint. Numerical results based on cloud attenuation derived
from atmospheric reanalysis data demonstrate that HAP diversity
improves FSO backhaul reliability. QARO achieves higher average
per-user throughput and lower user-service outage probability
than the equal allocation and proportional fairness allocation
benchmarks.
\end{abstract}


\maketitle

\section{Introduction}

\subsection{Motivation and Background}

Non-terrestrial networks (NTNs), particularly low-Earth-orbit (LEO) satellite networks, are increasingly regarded as key enablers of wide-area and resilient connectivity, supporting remote-area services, emergency communications, maritime connectivity, and aeronautical applications~\cite{Azari_NTN_Survey}. The integration of satellite, aerial, and terrestrial infrastructures is further driving the development of multi-layer satellite--air--ground (SAG) communication architectures~\cite{Kodheli_Satcom_NewSpace}.

Coordinated free-space optical (FSO) and radio-frequency (RF) communication (CFRC) offers complementary transmission capabilities for such integrated networks. FSO links provide high-capacity transmission owing to their large available bandwidth, narrow beam divergence, and license-free spectrum usage~\cite{Khalighi_FSO_Survey}, with growing applications in next-generation satellite networks~\cite{Chaudhry_FSO_NextGen_SatNets}. RF links, in turn, can support user access and provide alternative connectivity under unfavorable optical propagation conditions. The foundations of cooperative optical and RF transmission have been established through relay-assisted FSO and mixed FSO and RF systems~\cite{MajidRelayAssisted,OnThePerformance_MixedFSORF}, with further developments in spectrum cooperation and energy-efficient space information networks~\cite{ShenjieGameTheoretic,Arienzo_GreenRFFSO}. These complementary capabilities motivate the integration of FSO and RF links across different network layers.

However, the practical deployment of CFRC-enabled SAG networks faces several challenges. LEO satellite mobility leads to continuous variations in satellite visibility, propagation distances, and link conditions~\cite{Azari_NTN_Survey,Kodheli_Satcom_NewSpace}. Meanwhile, FSO transmission is susceptible to cloud attenuation, atmospheric turbulence, geometric loss, and pointing errors, while high-frequency RF links may also experience weather-dependent degradation~\cite{Khalighi_FSO_Survey,Nguyen_RIS_UAV_SAGIN,Yahia_WeatherDependent_HybridRFFSO}. Such variations have implications beyond individual link performance. In particular, insufficient optical backhaul capacity can constrain the services supported by otherwise favorable RF access links~\cite{Nafees_BackhaulAware_HybridFSORF}. Maintaining reliable user service therefore requires coordination between backhaul availability and access-side resources under time-varying network conditions.

Motivated by these challenges, this paper investigates network-level service provisioning in cloud-affected SAG networks. The main contributions are summarized as follows.
\begin{itemize}

\item We establish a cloud-aware FSO backhaul model comprising
a direct satellite--gateway route and multiple reflected routes
enabled by reconfigurable intelligent surfaces (RISs)
mounted on high-altitude platforms (HAPs).
The RISs are modeled as ideal passive optical reflectors,
with the backhaul model accounting for time-varying satellite
visibility and cloud-induced attenuation.

\item We formulate slot-wise optimization problems for
user admission and resource allocation in FSO-backhauled
sub-6G access and complementary direct Ka-band satellite
access. To address these problems, we develop a
Quality-of-Service (QoS)-Aware Resource Optimization
(QARO) framework with sequentially ordered objectives
for sub-6G user admission, Ka-band user admission,
and aggregate throughput maximization.

\item Numerical results based on ERA5-derived cloud
attenuation models quantify the benefits of HAP route
diversity and demonstrate the performance gains of QARO
over equal allocation (EA) and proportional fairness
allocation (PFA) in terms of the number of users
satisfying the QoS requirement, average per-user
throughput, and user-service outage probability.

\end{itemize}

\subsection{Related Work}

Existing studies relevant to this work can be broadly categorized into three research directions: NTN resource management, CFRC-enabled SAG architectures, and weather-aware link modeling and optical network performance.

First, resource management in integrated terrestrial and non-terrestrial networks has been extensively investigated, as reviewed in~\cite{Azari_NTN_Survey,Kodheli_Satcom_NewSpace}. Representative studies address traffic offloading and load balancing~\cite{Benzaghta_UAV_TNNTN,Shahid_LoadBalancing_SatTer}, cooperative scheduling and power allocation~\cite{Moon_GroundSatellite_SchedulingPower}, and service-aware multi-connectivity~\cite{Dazhi_EESAMC_MLNTN}. Of particular relevance, Nafees \textit{et al.}~\cite{Nafees_BackhaulAware_HybridFSORF} incorporated weather-dependent FSO backhaul capacity into user association and throughput maximization in an unmanned aerial vehicle (UAV)-aided network, highlighting the importance of backhaul-aware resource management.

Second, CFRC-enabled SAG architectures have been investigated to exploit the complementary capabilities of optical and RF transmission across network layers. Nguyen \textit{et al.}~\cite{Nguyen_RIS_UAV_SAGIN} explored RIS-UAV-assisted FSO connectivity to mitigate cloud blockage in a HAP-based SAG network. In a related aerial-network setting, HAP-based multi-hop FSO and RF transmission was investigated for broadband connectivity in remote and rural areas~\cite{EnablingBroadband}. The theoretical foundations of optical RIS-assisted transmission have also been developed in~\cite{ajam2024opticalIRS}, including received-power scaling, phase-profile design, and optimal deployment.

Third, weather-aware satellite communications have been investigated through adaptive selection between FSO and RF links~\cite{Yahia_WeatherDependent_HybridRFFSO} and statistical cloud attenuation modeling~\cite{Le_CloudAttenuation_SatFSO}. Atmospheric channel characterization and link design have also been studied for ground-to-HAP, UAV-to-satellite, and hovering-UAV FSO systems~\cite{Safi_GroundToHAP_FSO,Li_UAVToSatellite_Optical,Wang_HoveringUAV_FSO}. At the network level, related studies have addressed optical ground-station selection and network availability~\cite{Lyras_OptimumMonthly_GSSelection,Gong_NetworkAvailability_FSO}, as well as transmission power, latency, and outage performance in optical satellite networks~\cite{Liang_FSOSatelliteNetworks_Performance}.

Despite these advances, the implications of optical backhaul capacity variations for QoS-constrained service provisioning in dynamic SAG networks remain less explored, particularly under the combined effects of satellite
mobility and cloud-induced backhaul variations. Our preliminary study~\cite{11443123} investigated cloud-affected FSO transmission with RIS-assisted multi-HAP diversity at the link level. The present work extends this mechanism to network-level service provisioning under time-varying backhaul and heterogeneous access conditions.

The remainder of this paper is organized as follows. Section~II presents the system architecture and channel models. Section~III formulates the user-admission and
resource-allocation problem. Section~IV develops the proposed QARO framework. Section~V presents the numerical results and performance evaluation. Finally, Section~VI concludes the paper.

\section{System Model}

\begin{figure}[t] \centerline{\includegraphics[width=\columnwidth,keepaspectratio,pagebox=cropbox]{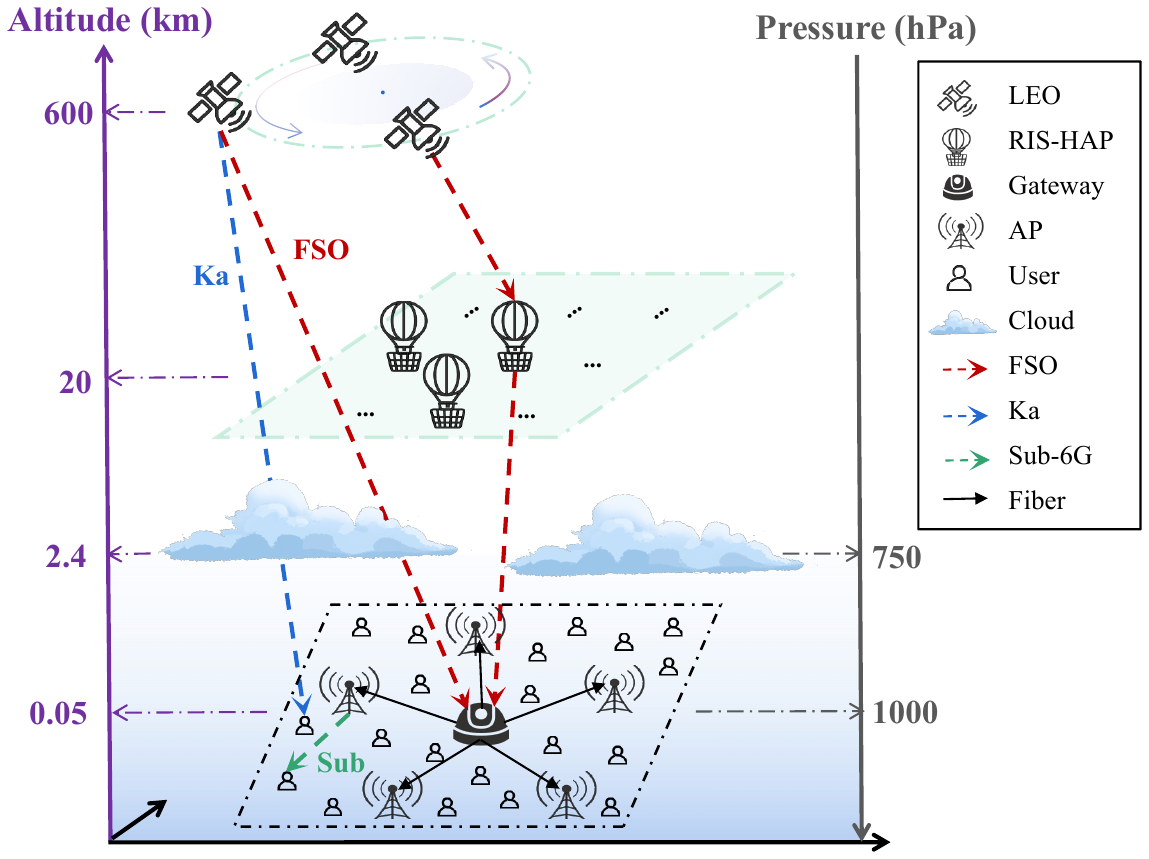}} \caption{Illustration of the considered integrated satellite--air--ground network architecture.} \label{fig_system_model} \end{figure}

As shown in Fig.~\ref{fig_system_model}, we consider an integrated SAG network comprising a LEO satellite layer, an aerial layer with multiple HAPs, each equipped with a passive RIS, and a terrestrial layer consisting of an optical gateway, multiple access points (APs), and ground users. Let \(M_H\) denote the total number of HAPs, indexed by
\(i=1,\ldots,M_H\). Let \(\mathcal U=\{1,\ldots,U\}\)
denote the set of ground users, indexed by \(u\), where
\(U\) is the total number of users.
The passive RIS carried by each HAP acts as an aerial optical
reflector, enabling satellite--HAP--gateway reflected FSO
backhaul routes in addition to the direct satellite--gateway
route. The optical gateway serves as the common terrestrial endpoint of all FSO backhaul routes and is located at the center of a circular terrestrial service area with diameter \(L\), within which ground users are uniformly distributed. Five APs are symmetrically deployed within the service area.

The HAPs are deployed at a common altitude on a regular
latitude--longitude grid centered on the optical gateway,
with fixed angular spacing in both latitude and longitude.
The HAP deployment region is not restricted to the
terrestrial service area, as the HAPs provide FSO
backhaul-route diversity rather than direct access to
ground users. Following our previous work~\cite{11443123},
spatial separation is introduced to mitigate the correlation
of cloud attenuation across different HAP--gateway links.
For tractability, cloud attenuation across these links is
assumed to be statistically independent.

The considered network supports two access paths for ground users. The primary path is an FSO-backhauled sub-6G terrestrial access path, in which downlink traffic is delivered from a visible LEO satellite to the optical gateway through the selected FSO backhaul route and then forwarded to users through the terrestrial AP layer. The complementary path provides direct Ka-band satellite access, allowing visible LEO satellites to serve users when the primary path is constrained by backhaul availability, cloud-induced attenuation, or terrestrial resource limitations.

\subsection{Network Geometry and Satellite Visibility}

\begin{figure}[t]
    \centering
    \includegraphics[width=\columnwidth,keepaspectratio,pagebox=cropbox]{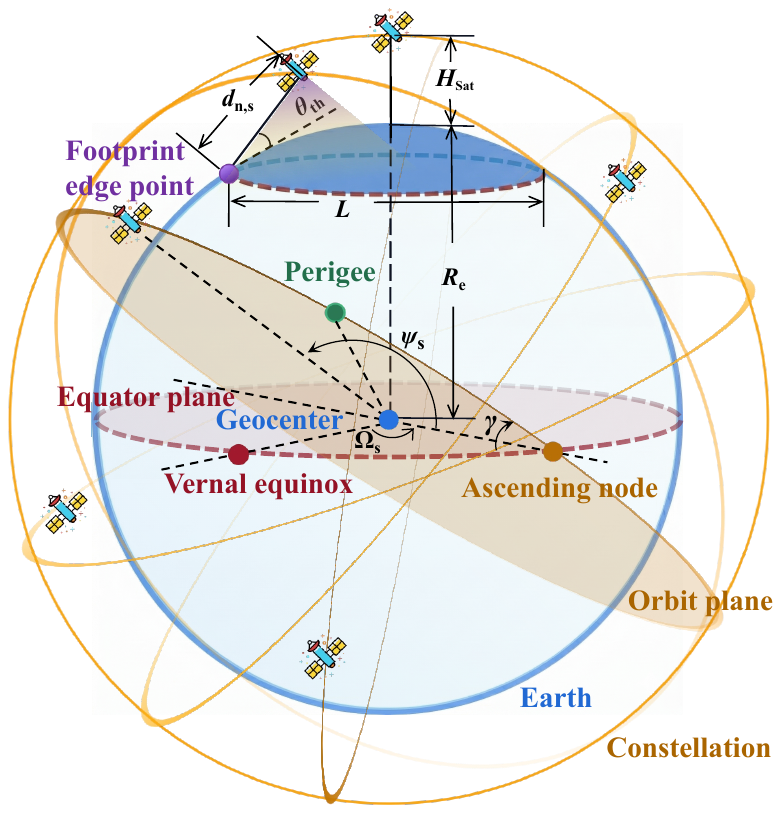}
    \caption{Illustration of the constellation geometry and the associated Earth-centered coordinate relationships.}
    \label{constellation}
\end{figure}

We establish a network geometry model to characterize
the propagation geometry of the considered links and
the time-varying connectivity of the LEO constellation. As illustrated in Fig.~\ref{constellation}, the model determines satellite positions and the corresponding slant ranges, elevation angles, and zenith angles relative to the optical gateway, each HAP, and each user~\cite{3gpp_tr38811,deng2021ultradense}. These geometric quantities are subsequently used to identify visible satellites.

For a circular LEO orbit, the orbital radius is \(a_{\mathrm{orb}}=R_e+H_{\mathrm{Sat}}\), where \(R_e\) denotes the Earth radius and \(H_{\mathrm{Sat}}\) is the satellite orbital altitude. The corresponding mean motion is
\begin{equation}
n_{\mathrm{mean}} = \sqrt{\frac{\mu}{a_{\mathrm{orb}}^3}},
\label{eq:mean_motion}
\end{equation}
where \(\mu=3.986004418\times10^{14}\,\mathrm{m^3/s^2}\) is the Earth's gravitational parameter. Let \(\tau\) denote the continuous elapsed time measured from a common reference epoch. For satellite \(s\), the argument of
latitude at time \(\tau\) is
\begin{equation}
\psi_s(\tau)=\psi_{s,0}+n_{\mathrm{mean}}\tau,
\label{eq:argument_latitude}
\end{equation}
where \(\psi_{s,0}\) denotes the initial argument of latitude.

Under the circular-orbit assumption, the position vector of satellite \(s\) in the Earth-centered inertial (ECI) frame is given by~\cite{hassan2024spaceris}
\begin{equation}
\begin{gathered}
\mathbf{q}_{s}^{\mathrm{ECI}}(\tau)=\\
a_{\mathrm{orb}}
{\setlength{\arraycolsep}{2pt}
\begin{bmatrix}
\cos \psi_s(\tau)\cos\Omega_s-\sin \psi_s(\tau)\cos\gamma\,\sin\Omega_s\\
\cos \psi_s(\tau)\sin\Omega_s+\sin \psi_s(\tau)\cos\gamma\,\cos\Omega_s\\
\sin \psi_s(\tau)\sin\gamma
\end{bmatrix}},
\end{gathered}
\label{eq:sat_pos_eci}
\end{equation}
where \(\Omega_s\) denotes the right ascension of the ascending node (RAAN) and \(\gamma\) is the orbital inclination.

To account for the Earth's rotation, we adopt a
constant-rate Earth-rotation model. The Earth-rotation
angle is
\begin{equation}
\theta_{\mathrm E}(\tau)
=
\theta_{\mathrm{E},0}
+
\omega_{\mathrm E}\tau,
\label{eq:earth_rotation_angle}
\end{equation}
where \(\theta_{\mathrm{E},0}\) is the initial
Earth-rotation angle and
\(\omega_{\mathrm E}=7.2921150\times10^{-5}\,\mathrm{rad/s}\)
is the Earth-rotation rate. At the common reference
epoch \(\tau=0\), the ECI and Earth-centered Earth-fixed
(ECEF) \(x\)-axes are assumed to be aligned, giving
\(\theta_{\mathrm{E},0}=0\). Using the passive
coordinate-rotation convention, the ECI-to-ECEF
transformation and the resulting satellite position are
\begin{equation}
\begin{aligned}
\mathbf{T}_{\mathrm{ECI}\rightarrow\mathrm{ECEF}}(\tau)
&=
\begin{bmatrix}
\cos\theta_{\mathrm{E}}(\tau) & \sin\theta_{\mathrm{E}}(\tau) & 0\\
-\sin\theta_{\mathrm{E}}(\tau) & \cos\theta_{\mathrm{E}}(\tau) & 0\\
0 & 0 & 1
\end{bmatrix},\\
\mathbf{q}_{s}^{\mathrm{ECEF}}(\tau)
&=
\mathbf{T}_{\mathrm{ECI}\rightarrow\mathrm{ECEF}}(\tau)
\mathbf{q}_{s}^{\mathrm{ECI}}(\tau).
\end{aligned}
\label{eq:sat_pos_ecef}
\end{equation}

Let \(n\) index the non-satellite nodes involved in satellite links, namely the optical gateway, the HAPs, and the users. Under the spherical-Earth assumption, the ECEF position vector of node \(n\) is given by
\begin{equation}
\mathbf{q}_{n} =
(R_e+H_n)
\begin{bmatrix}
\cos \phi_n \cos \zeta_n \\
\cos \phi_n \sin \zeta_n \\
\sin \phi_n
\end{bmatrix},
\label{eq:node_pos_ecef}
\end{equation}
where \(H_n\), \(\phi_n\), and \(\zeta_n\) denote the altitude, latitude, and longitude of node \(n\), respectively. The corresponding local zenith unit vector is
\begin{equation}
\hat{\mathbf{u}}_n=\frac{\mathbf{q}_n}{\|\mathbf{q}_n\|}.
\label{eq:local_zenith}
\end{equation}
The orbital geometry is modelled using ideal circular two-body motion and uniform Earth rotation, neglecting orbital perturbations.

The system operates in hourly time slots indexed by \(k\),
with satellite positions sampled at regular intervals within
each slot. For node \(n\) and satellite \(s\), the slant range
and elevation angle at time \(\tau\) are respectively given by
\begin{equation}
d_{n,s}(\tau)=
\left\lVert
\mathbf{q}_{s}^{\mathrm{ECEF}}(\tau)-\mathbf{q}_{n}
\right\rVert,
\label{eq:slant_range}
\end{equation}
and
\begin{equation}
\theta_{n,s}(\tau)=
\arcsin\!\left(
\frac{
\left(\mathbf{q}_{s}^{\mathrm{ECEF}}(\tau)-\mathbf{q}_{n}\right)
\cdot\hat{\mathbf{u}}_{n}
}{
d_{n,s}(\tau)
}
\right).
\label{eq:elevation_angle}
\end{equation}
Satellite \(s\) is visible from node \(n\) at time \(\tau\)
if \(\theta_{n,s}(\tau)\geq\theta_{\mathrm{th}}\),
where \(\theta_{\mathrm{th}}\) is the minimum elevation angle.

At the slot level, satellite \(s\) is considered visible
from node \(n\) if the visibility condition is satisfied
at any sampled instant within slot \(k\). For each visible
node--satellite pair, the representative slant range
\(d_{n,s}(k)\) is defined as the minimum slant range over
its visible samples, with \(\theta_{n,s}(k)\) denoting
the elevation angle at the corresponding sampling instant
and \(\xi_{n,s}(k)=\pi/2-\theta_{n,s}(k)\) the associated
zenith angle. Link rates are evaluated using this
representative geometry without weighting by intra-slot
visibility durations or modelling intra-slot handovers.
Let \(\mathcal{S}_G(k)\) and \(\mathcal{V}_u(k)\)
denote the sets of satellites visible from the gateway
and user \(u\) in slot \(k\), respectively.

For each HAP--gateway link, the slant range and
elevation angle are calculated analogously to
\eqref{eq:slant_range} and \eqref{eq:elevation_angle}
using the HAP and gateway positions, with the
gateway as the reference node. The resulting
propagation geometry is time-invariant.

\subsection{FSO Backhaul Model}
For each gateway-visible satellite, the FSO backhaul comprises
a direct satellite--gateway route and, when feasible,
reflected routes through the RIS-equipped HAPs. Hereafter,
a \emph{link} denotes a single physical FSO connection
between two nodes, whereas a \emph{route} denotes a complete
satellite-to-gateway backhaul path.

\subsubsection{Basic FSO Channel Components}

Let \(h^{SG}\), \(h^{SH}\), and \(h^{HG}\) denote the
channel power gains of the satellite--gateway,
satellite--HAP, and HAP--gateway FSO links, respectively.
The physical FSO links are characterized by three nonnegative
power-transfer factors: \(h_t\) denotes turbulence-induced
fading, \(h_p\) denotes combined geometric coupling and
pointing loss, and \(h_c\) denotes the cloud attenuation factor.
The resulting link-specific channel gains are given by
\begin{equation}
\begin{aligned}
h^{SG} &= h_t^{SG}h_p^{SG}h_c^{SG},\\
h^{SH} &= h_p^{SH},\\
h^{HG} &= h_t^{HG}h_p^{HG}h_c^{HG}.
\end{aligned}
\label{eq:physical_fso_links}
\end{equation}
For notational simplicity, node and time indices are omitted in this subsection.

\emph{Turbulence fading:}
Following the atmospheric-turbulence model in~\cite{andrews2005laser},
the refractive-index structure parameter is characterized by the
Hufnagel--Valley profile
\begin{equation}
\begin{aligned}
&C_n^2(H)
={}0.00594\left(\frac{V_{\mathrm{wind}}}{27}\right)^2
(10^{-5}H)^{10}\exp\!\left(-\frac{H}{1000}\right)\\
&\quad+2.7\times10^{-16}\exp\!\left(-\frac{H}{1500}\right)
+C_n^2(0)\exp\!\left(-\frac{H}{100}\right),
\end{aligned}
\label{eq:hv_model}
\end{equation}
where \(H\) denotes the altitude above ground level,
\(V_{\mathrm{wind}}\) is the high-altitude wind-speed
parameter, and \(C_n^2(0)\) is the nominal ground-level
refractive-index structure parameter.
Under the plane-wave approximation for downlink propagation
with a point receiver, the Rytov variance is given by
\begin{equation}
\sigma_R^2
=
2.25\,k_w^{7/6}\sec^{11/6}(\xi)
\int_{H_{\mathrm{low}}}^{H_{\mathrm{up}}}
C_n^2(H)(H-H_{\mathrm{low}})^{5/6}\,\mathrm{d}H,
\label{eq:rytov_variance}
\end{equation}
where \(H_{\mathrm{low}}\) and \(H_{\mathrm{up}}\) denote
the lower and upper endpoint altitudes, respectively,
\(\xi\) is the zenith angle of the considered link, and \(k_w=2\pi/\lambda_o\)
is the optical wavenumber with \(\lambda_o\) denoting
the optical wavelength.
Under weak turbulence, the log-amplitude variance is
approximated by \(\sigma_\chi^2=\sigma_R^2/4\).
The turbulence-fading coefficient \(h_t\) is modeled as
a unit-mean lognormal random variable with probability
density function
\begin{equation}
f_{h_t}(h_t)
=
\frac{1}{2\sqrt{2\pi}\sigma_\chi h_t}
\exp\!\left[
-\frac{\left(\ln h_t+2\sigma_\chi^2\right)^2}
{8\sigma_\chi^2}
\right],
\quad h_t>0.
\label{eq:lognormal_turbulence}
\end{equation}

\emph{Geometric and pointing loss:}
Following the finite-aperture pointing-error model of Farid and
Hranilovic~\cite{farid2007outage}, the combined geometric and pointing
coefficient is
\begin{equation}
h_p(d_p)
\approx
A_0
\exp\!\left(
-\frac{2d_p^2}{w_{d,\mathrm{eq}}^2}
\right),
\label{eq:pointing_model}
\end{equation}
where \(A_0=[\operatorname{erf}(v)]^2\) denotes the maximum collected
power fraction under perfect alignment,
\(v=\sqrt{\pi}a_{\mathrm{rx}}/(\sqrt{2}w_d)\), and
\(a_{\mathrm{rx}}=D_{\mathrm{rx}}/2\) is the receiver-aperture radius.
The equivalent beam radius is
\(w_{d,\mathrm{eq}}^2
=w_d^2\sqrt{\pi}\operatorname{erf}(v)/
[2v\exp(-v^2)]\).

The physical beam radius \(w_d\) is evaluated using the effective
coherence-length approximation adopted in the Gaussian-beam pointing
model~\cite{andrews2005laser,farid2007outage}. Specifically, the
transmitter beam waist is
\(w_0=D_{\mathrm{tx}}/(\sqrt{2}\pi)\), the coherence length is
\(\rho_0=
[0.55k_w^2\int_{H_{\mathrm{low}}}^{H_{\mathrm{up}}}
C_n^2(H)\,dH]^{-3/5}\), and the turbulence-broadening factor is
\(\epsilon=1+2w_0^2/\rho_0^2\), yielding
\(w_d=w_0\sqrt{1+\epsilon
[\lambda_o d/(\pi w_0^2)]^2}\)
at propagation distance \(d\). Here, the altitude integral represents
the path-dependent turbulence term under the adopted implementation
approximation. The appropriate transmitter and
receiver apertures and pointing-jitter parameters for each physical
link are given in Table~\ref{tab:geom_fso_atm}. The radial displacement
\(d_p\) is Rayleigh distributed under independent zero-mean Gaussian
transverse pointing jitter.

\emph{Cloud attenuation:}
Following the Kim visibility model in~\cite{kim2001comparison}, the
cloud attenuation is characterized through the layer-dependent
visibility. Let \(M\) denote the total number of cloud layers.
For cloud layer \(m\) in slot \(k\), the cloud-droplet
number concentration is given by
\begin{equation}
N_{c,m}(k)
=
\frac{L_m(k)}
{\frac{4}{3}\pi a_c^3\rho_w\times10^{-6}},
\label{eq:cloud_droplet_concentration}
\end{equation}
where \(L_m(k)\) denotes the cloud liquid water content (CLWC) in
\(\mathrm{g/m^3}\), \(a_c\) is the mean cloud-droplet radius in
\(\mu\mathrm{m}\), and \(\rho_w=1~\mathrm{g/cm^3}\) is the density of
liquid water. The corresponding cloud visibility is estimated as
\begin{equation}
V_m(k)
=
\frac{1.002}
{\left[L_m(k)N_{c,m}(k)\right]^{0.6473}},
\label{eq:cloud_visibility}
\end{equation}
where \(V_m(k)\) is expressed in kilometres.

The extinction coefficient of cloud layer \(m\) in slot \(k\) is then
\begin{equation}
\beta_m(k)
=
\frac{3.91}{V_m(k)}
\left(\frac{\lambda_o}{550}\right)^{-\delta_m(k)},
\label{eq:kim_extinction}
\end{equation}
where \(\lambda_o\) is expressed in nanometres. The visibility-dependent
exponent \(\delta_m(k)\) is given by
\begin{equation}
\delta_m(k)
=
\begin{cases}
1.6, & V_m(k)>50,\\
1.3, & 6<V_m(k)\leq50,\\
0.16V_m(k)+0.34, & 1<V_m(k)\leq6,\\
V_m(k)-0.5, & 0.5<V_m(k)\leq1,\\
0, & V_m(k)\leq0.5.
\end{cases}
\label{eq:kim_model}
\end{equation}
The resulting cloud power-transfer coefficient is
\begin{equation}
h_c(k)
=
\exp\!\left[
-\sum_{m=1}^{M}
\beta_m(k)
\frac{\Delta H}{\sin\theta}
\right],
\label{eq:cloud_attenuation}
\end{equation}
where \(\Delta H\) denotes the cloud-layer thickness
and \(\theta\) is the elevation angle of the considered
link. The corresponding cloud attenuation in dB is
\(A_c(k)=-10\log_{10}h_c(k)\).

\subsubsection{Direct and Reflected FSO Backhaul Route Modeling}

We index the direct satellite--gateway route by \(l=0\), while
\(l=i\), \(i=1,\ldots,M_H\), denotes the reflected route through
HAP \(i\). Using the physical-link coefficients defined above, the effective backhaul coefficient from satellite
\(s\) to the gateway over route \(l\) in slot \(k\) is
\begin{equation}
h_{s,l}^{\mathrm{bh}}(k)
=
\begin{cases}
h_s^{SG}(k), & l=0,\\
h_{s,i}^{SH}(k)h_i^{HG}(k),
& l=i,\quad i=1,\ldots,M_H.
\end{cases}
\label{eq:unified_backhaul_channel}
\end{equation}
The HAP-borne RIS is modeled as an ideal passive optical reflector that
redirects the incident FSO beam toward the gateway. Optical RIS analysis
shows that the received-power scaling depends on the surface geometry and
operating regime, while different phase-shift profiles can yield the same
received power outside the saturation regime~\cite{ajam2024opticalIRS}.
Since the present work focuses on backhaul-route diversity and network-level
resource optimization rather than optical wavefront design, RIS-specific
reflection loss and phase-profile optimization are not considered here.
Accordingly, the reflected-route coefficient is represented by the cascaded
satellite--HAP and HAP--gateway link coefficients in
\eqref{eq:unified_backhaul_channel}. Following the intensity-modulation/direct-detection
(IM/DD) achievable rate model in~\cite{Nafees_BackhaulAware_HybridFSORF}, the achievable FSO
backhaul rate over route \(l\) is
\begin{equation}
C_{s,l}^{\mathrm{bh}}(k)
=
\frac{W_o}{2}
\log_2\!\left(
1+
\frac{e\rho^2P_t^2
[h_{s,l}^{\mathrm{bh}}(k)]^2}
{2\pi\sigma_o^2}
\right),
\label{eq:bh_capacity_path}
\end{equation}
where \(W_o\), \(P_t\), \(\rho\), and \(\sigma_o^2\) denote the
optical bandwidth, transmit power, photodetector responsivity, and
receiver-noise variance, respectively.

For each gateway-visible satellite \(s\in\mathcal S_G(k)\), let
\(\mathcal H_s(k)\subseteq\{1,\ldots,M_H\}\) denote the set of HAPs
from which satellite \(s\) is visible in slot \(k\) according to the
visibility criterion defined in Section~II-A. For each candidate
satellite, the backhaul selection first identifies the strongest
available reflected route and then compares it with the direct
route, thereby exploiting route selection diversity to mitigate
the risk of cloud-induced outage.

When \(\mathcal H_s(k)\neq\varnothing\), the best reflected-route
capacity is
\begin{equation}
C_{s,\mathrm{ref}}^\star(k)
=
\max_{i\in\mathcal H_s(k)}
C_{s,i}^{\mathrm{bh}}(k).
\label{eq:hap_diversity_selection}
\end{equation}

The best backhaul capacity available from satellite \(s\) is
then
\begin{equation}
C_s^\star(k)
=
\begin{cases}
\max\!\left\{
C_{s,0}^{\mathrm{bh}}(k),
C_{s,\mathrm{ref}}^\star(k)
\right\},
& \mathcal H_s(k)\neq\varnothing,\\
C_{s,0}^{\mathrm{bh}}(k),
& \mathcal H_s(k)=\varnothing.
\end{cases}
\label{eq:per_satellite_route_selection}
\end{equation}

Finally, the selected FSO backhaul capacity is
\begin{equation}
C_0(k)
=
\begin{cases}
\displaystyle
\max_{s\in\mathcal S_G(k)} C_s^\star(k),
& \mathcal S_G(k)\neq\varnothing,\\
0,
& \mathcal S_G(k)=\varnothing.
\end{cases}
\label{eq:selected_backhaul_capacity}
\end{equation}
The selected capacity \(C_0(k)\) defines the FSO backhaul budget available
to the sub-6G access network in slot \(k\).

\subsection{RF Access-Link Models}

The RF access layer comprises terrestrial sub-6G links from the APs
to ground users and direct Ka-band links from LEO satellites to users.
Throughout this subsection, \(h^{\mathrm{Sub}}\) and \(h^{\mathrm{Ka}}\)
denote the corresponding effective complex channel coefficients,
\(g^{\mathrm{Sub}}\) and \(g^{\mathrm{Ka}}\) denote their channel power gains,
and \(R^{\mathrm{Sub}}\) and \(R^{\mathrm{Ka}}\) denote the achievable access
rates. The two access links are characterized below in terms of
large-scale propagation loss, effective channel coefficient, and
achievable rate.

\subsubsection{Sub-6G Terrestrial Access Link}

Each user \(u\) is associated with its nearest sub-6G AP.
The large-scale path loss \(PL_u^{\mathrm{Sub}}\), expressed in dB,
is evaluated using the non-line-of-sight (NLOS) rural macrocell
(RMa) model specified in 3GPP TR 38.901~\cite{3gpp38901}.
Accounting for shadow fading and Rayleigh small-scale fading,
the effective complex channel coefficient is given by
\begin{equation}
h_u^{\mathrm{Sub}}(k)
=
\sqrt{G_t^{\mathrm{Sub}}G_r^{\mathrm{Sub}}}\,
10^{-\left(PL_u^{\mathrm{Sub}}
+X_u^{\mathrm{SF,Sub}}\right)/20}\,
\alpha_u^{\mathrm{Ray}}(k),
\label{eq:sub_channel}
\end{equation}
where \(G_t^{\mathrm{Sub}}\) and \(G_r^{\mathrm{Sub}}\) are the AP
and user antenna gains in linear scale, respectively,
\(X_u^{\mathrm{SF,Sub}}\sim
\mathcal{N}(0,(\sigma_{\mathrm{SF}}^{\mathrm{Sub}})^2)\)
denotes the shadow fading in dB, and
\(\alpha_u^{\mathrm{Ray}}(k)\sim\mathcal{CN}(0,1)\) denotes the
Rayleigh fading coefficient. The corresponding channel power gain is
\begin{equation}
g_u^{\mathrm{Sub}}(k)
=
\left|h_u^{\mathrm{Sub}}(k)\right|^2.
\label{eq:sub_power_gain}
\end{equation}

If user \(u\) is allocated bandwidth \(B_u^{\mathrm{Sub}}(k)\) and
transmit power \(p_u^{\mathrm{Sub}}(k)\), its achievable sub-6G access
rate is
\begin{equation}
R_u^{\mathrm{Sub}}(k)
=
B_u^{\mathrm{Sub}}(k)
\log_2\!\left(
1+
\frac{
p_u^{\mathrm{Sub}}(k)g_u^{\mathrm{Sub}}(k)
}{
N_0^{\mathrm{Sub}}B_u^{\mathrm{Sub}}(k)
}
\right),
\label{eq:sub_rate}
\end{equation}
where
\(N_0^{\mathrm{Sub}}
=k_{\mathrm B}T_0 10^{\mathrm{NF}_{\mathrm{Sub}}/10}\)
is the receiver noise power spectral density,
\(k_{\mathrm B}\) is Boltzmann's constant,
\(T_0\) is the reference noise temperature, and
\(\mathrm{NF}_{\mathrm{Sub}}\) is the sub-6G receiver noise figure.

\subsubsection{Ka-Band Satellite Access Link}

For the direct satellite access link from satellite \(s\) to user
\(u\), the large-scale propagation loss follows the NTN channel
framework in~\cite{3gpp_tr38811}. The free-space path loss is
\begin{equation}
\begin{aligned}
PL^{\mathrm{FSPL}}_{s,u}(k)
&=
32.45
+20\log_{10}\!\left(f_{\mathrm{Ka}}[\mathrm{MHz}]\right)\\
&\quad
+20\log_{10}\!\left(d_{u,s}(k)[\mathrm{km}]\right),
\end{aligned}
\label{eq:ka_fspl}
\end{equation}
where \(f_{\mathrm{Ka}}\) is the Ka-band carrier frequency and
\(d_{u,s}(k)\) is the representative slot-level satellite--user
slant range defined in Section~II-A.

The overall Ka-band path loss is
\begin{equation}
\begin{aligned}
PL^{\mathrm{Ka}}_{s,u}(k)
={}&
PL^{\mathrm{FSPL}}_{s,u}(k)
+X^{\mathrm{SF}}_{s,u}(k)\\
&+
PL_{\mathrm{gas}}
+PL_{\mathrm{sc}}
+PL^{\mathrm{cloud}}_{s,u}(k),
\end{aligned}
\label{eq:ka_total_pl}
\end{equation}
where
\(X^{\mathrm{SF}}_{s,u}(k)\sim
\mathcal N(0,\sigma_{\mathrm{SF}}^2)\)
denotes the shadow-fading term in dB,
\(PL_{\mathrm{gas}}\) and \(PL_{\mathrm{sc}}\) denote the gaseous
and scintillation losses, respectively, and
\(PL^{\mathrm{cloud}}_{s,u}(k)\) accounts for
cloud-induced attenuation.

Following~\cite{itur_p840}, the Ka-band cloud attenuation is modeled as
\begin{equation}
PL^{\mathrm{cloud}}_{s,u}(k)
=
\frac{K_l}{\cos\xi_{u,s}(k)}\,
\mathrm{CLWC}_{\mathrm{RF}}(k),
\label{eq:ka_cloud}
\end{equation}
where \(K_l\) is the specific cloud attenuation coefficient,
\(\mathrm{CLWC}_{\mathrm{RF}}(k)\) denotes the vertically integrated
cloud liquid water content in slot \(k\), and
\(\xi_{u,s}(k)\) is the corresponding zenith angle.

Based on the resulting path loss, the effective Ka-band channel
coefficient is
\begin{equation}
h^{\mathrm{Ka}}_{s,u}(k)
=
\sqrt{G_t^{\mathrm{Ka}}G_r^{\mathrm{Ka}}}\,
10^{-PL^{\mathrm{Ka}}_{s,u}(k)/20}\,
\alpha^{\mathrm{Ric}}_{s,u}(k),
\label{eq:ka_channel}
\end{equation}
where \(G_t^{\mathrm{Ka}}\) and \(G_r^{\mathrm{Ka}}\) denote the
satellite and user antenna gains, respectively, and
\(\alpha^{\mathrm{Ric}}_{s,u}(k)\) is the Rician fading coefficient.
Under the adopted channel model, Doppler is represented
by a phase term that does not affect the channel power
gain and is therefore omitted from the rate calculation. The
corresponding channel power gain is
\begin{equation}
g^{\mathrm{Ka}}_{s,u}(k)
=
\left|h^{\mathrm{Ka}}_{s,u}(k)\right|^2.
\label{eq:ka_power_gain}
\end{equation}

If user \(u\) is allocated bandwidth \(B_u^{\mathrm{Ka}}(k)\) and
transmit power \(p_u^{\mathrm{Ka}}(k)\), its achievable Ka-band access
rate is
\begin{equation}
R^{\mathrm{Ka}}_{s,u}(k)
=
B_u^{\mathrm{Ka}}(k)
\log_2\!\left(
1+
\frac{
p_u^{\mathrm{Ka}}(k)g^{\mathrm{Ka}}_{s,u}(k)
}{
N_0^{\mathrm{Ka}}B_u^{\mathrm{Ka}}(k)
}
\right),
\label{eq:ka_rate}
\end{equation}
where
\(N_0^{\mathrm{Ka}}
=k_{\mathrm B}T_0 10^{\mathrm{NF}_{\mathrm{Ka}}/10}\)
is the Ka-band receiver noise power spectral density, and
\(\mathrm{NF}_{\mathrm{Ka}}\) is the corresponding receiver noise
figure.

\section{Problem Formulation}
\label{sec:problem_formulation}

We formulate three sequential slot-wise optimization problems under a prescribed primary–complementary gain-priority policy. The primary admission set is selected first and subsequently held fixed when determining complementary admission. The first problem,
\(\mathcal P_1\), maximizes the number of users admitted through the
primary FSO-backhauled sub-6G path subject to the available access
resources, the selected FSO backhaul, and the minimum
quality-of-service (QoS) requirement. After the primary admission set
is fixed, \(\mathcal P_2\) maximizes the number of remaining eligible
users admitted through complementary direct Ka-band access. Finally,
with both admission sets fixed, \(\mathcal P_3\) reallocates the
available radio resources to maximize the aggregate delivered
throughput while preserving both admission cardinalities and the QoS
requirement of every admitted user. The FSO backhaul route is selected
before the user-level optimization, and its capacity \(C_0(k)\), given
by \eqref{eq:selected_backhaul_capacity}, defines the available
backhaul budget for the primary path.

\subsection{Service Model and Feasibility Constraints}
\label{subsec:problem_constraints}

For each user \(u\in\mathcal{U}\) with
\(\mathcal{V}_u(k)\neq\varnothing\), the serving satellite
for direct Ka-band access is selected as
\begin{equation}
s_u^\star(k)
=
\arg\max_{s\in\mathcal{V}_u(k)}
g_{s,u}^{\mathrm{Ka}}(k),
\end{equation}
yielding the effective Ka-band channel power gain
\begin{equation}
\bar{g}_u^{\mathrm{Ka}}(k)
\triangleq
g_{s_u^\star(k),u}^{\mathrm{Ka}}(k)
=
\max_{s\in\mathcal{V}_u(k)}
g_{s,u}^{\mathrm{Ka}}(k).
\end{equation}
The resulting access rate is denoted by
\(R_u^{\mathrm{Ka}}(k)\triangleq
R_{s_u^\star(k),u}^{\mathrm{Ka}}(k)\).
For users with \(\mathcal{V}_u(k)=\varnothing\),
\(R_u^{\mathrm{Ka}}(k)=0\).

Let \(x_u(k)\) and \(y_u(k)\) denote the binary admission
indicators for the FSO-backhauled sub-6G and direct Ka-band
paths, respectively, satisfying
\begin{equation}
x_u(k),y_u(k)\in\{0,1\},
\qquad
\forall u\in\mathcal U.
\label{eq:C_binary}
\end{equation}
Each indicator equals one if the user is admitted through
the corresponding path and zero otherwise, with \(y_u(k)=0\)
when \(\mathcal V_u(k)=\varnothing\).
The corresponding bandwidth and transmit-power allocations
are denoted by \(B_u^{\mathrm{Sub}}(k)\),
\(p_u^{\mathrm{Sub}}(k)\), \(B_u^{\mathrm{Ka}}(k)\),
and \(p_u^{\mathrm{Ka}}(k)\). The admission cardinalities are
\begin{equation}
\begin{aligned}
N_{\mathrm{Sub}}(k)
&=
\sum_{u\in\mathcal U}x_u(k),\\
N_{\mathrm{Ka}}(k)
&=
\sum_{u\in\mathcal U}y_u(k).
\end{aligned}
\label{eq:III_user_cardinalities}
\end{equation}

The sub-6G access rate \(R_u^{\mathrm{Sub}}(k)\) characterizes the
air-interface capability, whereas the rate delivered through the
complete primary path may additionally be limited by the FSO
backhaul. Let \(r_u^{\mathrm{Sub}}(k)\) denote the actual rate
delivered to user \(u\) through the primary path,
which cannot exceed the achievable sub-6G access rate.
Accordingly,
\begin{equation}
0\leq r_u^{\mathrm{Sub}}(k)
\leq x_u(k)R_u^{\mathrm{Sub}}(k).
\end{equation}
Since direct Ka-band access bypasses the FSO backhaul,
its achievable rate is assumed to be fully delivered
upon admission. The delivered rate of user \(u\) is
\begin{equation}
R_u(k)
=
r_u^{\mathrm{Sub}}(k)
+
y_u(k)R_u^{\mathrm{Ka}}(k),
\label{eq:III_user_rate}
\end{equation}
and the aggregate delivered throughput is
\begin{equation}
R_{\mathrm{sum}}(k)
=
\sum_{u\in\mathcal U}R_u(k).
\label{eq:III_sum_rate}
\end{equation}

For notational simplicity, the slot index \(k\) is omitted hereafter.
Each user can be admitted through at most one service path,
\begin{equation}
x_u+y_u\leq1,
\qquad
\forall u\in\mathcal U.
\label{eq:C_admit}
\end{equation}
Following the backhaul-aware principle in~\cite{Nafees_BackhaulAware_HybridFSORF},
the aggregate delivered rate over the primary path
cannot exceed the selected FSO backhaul capacity,
\begin{equation}
\sum_{u\in\mathcal U}
r_u^{\mathrm{Sub}}
\leq
C_0.
\label{eq:C_backhaul}
\end{equation}
To ensure QoS, each admitted user must satisfy
the minimum delivered-rate requirement,
\begin{equation}
R_u
\geq
(x_u+y_u)R_{\min},
\qquad
\forall u\in\mathcal U,
\label{eq:C_QoS}
\end{equation}
where \(R_{\min}>0\) is the minimum required rate.

Let \(B_{\mathrm{Sub}}\) and \(P_{\mathrm{Sub}}\) denote the pooled
bandwidth and transmit-power budgets of the terrestrial sub-6G access
layer, and let \(B_{\mathrm{total}}\) and \(P_{\mathrm{total}}\)
denote the corresponding Ka-band resource pools. The resource
constraints are
\begin{equation}
\sum_{u\in\mathcal U}B_u^{\mathrm{Sub}}
\leq
B_{\mathrm{Sub}},
\qquad
\sum_{u\in\mathcal U}p_u^{\mathrm{Sub}}
\leq
P_{\mathrm{Sub}},
\label{eq:C_sub_resource}
\end{equation}
and
\begin{equation}
\sum_{u\in\mathcal U}B_u^{\mathrm{Ka}}
\leq
B_{\mathrm{total}},
\qquad
\sum_{u\in\mathcal U}p_u^{\mathrm{Ka}}
\leq
P_{\mathrm{total}},
\label{eq:C_ka_resource}
\end{equation}
The allocated resources are activated by the corresponding admission
decisions:
\begin{equation}
\begin{aligned}
0
&\leq B_u^{\mathrm{Sub}}
\leq x_u B_{\mathrm{Sub}},
&
0
&\leq p_u^{\mathrm{Sub}}
\leq x_u P_{\mathrm{Sub}},\\
0
&\leq B_u^{\mathrm{Ka}}
\leq y_u B_{\mathrm{total}},
&
0
&\leq p_u^{\mathrm{Ka}}
\leq y_u P_{\mathrm{total}},
\end{aligned}
\quad
\forall u\in\mathcal U.
\label{eq:C_resource_activation}
\end{equation}

\subsection{Sequential User-Admission Problems}
\label{subsec:sequential_admission}

Under the adopted gain-priority policy, users are ranked
in descending order of their sub-6G channel power gains,
\[
g_{u_{[1]}}^{\mathrm{Sub}}
\geq
g_{u_{[2]}}^{\mathrm{Sub}}
\geq
\cdots
\geq
g_{u_{[|\mathcal U|]}}^{\mathrm{Sub}}.
\]
For \(N=0,\ldots,|\mathcal U|\), define the top-\(N\)
user prefix as
\begin{equation}
\mathcal A_{\mathrm{Sub}}^{(N)}
=
\left\{
u_{[1]},\ldots,u_{[N]}
\right\},
\label{eq:III_sub_topN}
\end{equation}
with \(\mathcal A_{\mathrm{Sub}}^{(0)}=\varnothing\).
A prefix is feasible if all its users can be jointly served
under the applicable constraints in Section~III-A,
with feasibility characterized in Section~III-C. The primary-path admission problem is
\begin{equation}
\mathcal P_1:\qquad
N_{\mathrm{Sub}}^\star
=
\max
\left\{
N:
\mathcal A_{\mathrm{Sub}}^{(N)}
\text{ is feasible}
\right\},
\label{eq:P_sub}
\end{equation}
which determines
\(
\mathcal U_{\mathrm{Sub}}^\star
=
\mathcal A_{\mathrm{Sub}}^{(N_{\mathrm{Sub}}^\star)}
\).

After the primary admission set is fixed, define
\[
\mathcal U_{\mathrm{rem}}
=
\mathcal U
\setminus
\mathcal U_{\mathrm{Sub}}^\star .
\]
Only users with at least one visible satellite are eligible for
complementary Ka-band admission, giving
\begin{equation}
\mathcal U_{\mathrm{Ka}}^{\mathrm{cand}}
=
\left\{
u\in\mathcal U_{\mathrm{rem}}:
\mathcal V_u\neq\varnothing
\right\}.
\label{eq:III_ka_candidate_set}
\end{equation}
The candidates are ranked in descending order of their effective
Ka-band channel gains,
\[
\bar g_{v_{[1]}}^{\mathrm{Ka}}
\geq
\bar g_{v_{[2]}}^{\mathrm{Ka}}
\geq
\cdots
\geq
\bar g_{v_{[|\mathcal U_{\mathrm{Ka}}^{\mathrm{cand}}|]}}^{\mathrm{Ka}},
\]
and the corresponding top-\(N\) prefix is
\begin{equation}
\mathcal A_{\mathrm{Ka}}^{(N)}
=
\left\{
v_{[1]},\ldots,v_{[N]}
\right\},
\qquad
0\leq N
\leq
|\mathcal U_{\mathrm{Ka}}^{\mathrm{cand}}|,
\label{eq:III_ka_topN}
\end{equation}
with \(\mathcal A_{\mathrm{Ka}}^{(0)}=\varnothing\).
The complementary admission problem is
\begin{equation}
\mathcal P_2:\qquad
N_{\mathrm{Ka}}^\star
=
\max
\left\{
N:
\mathcal A_{\mathrm{Ka}}^{(N)}
\text{ is feasible}
\right\},
\label{eq:P_ka}
\end{equation}
which determines
\(
\mathcal U_{\mathrm{Ka}}^\star
=
\mathcal A_{\mathrm{Ka}}^{(N_{\mathrm{Ka}}^\star)}
\).
Since \(\mathcal P_2\) is solved only over users remaining after
\(\mathcal P_1\), complementary admission cannot reduce
\(N_{\mathrm{Sub}}^\star\).

\subsection{Fixed-Set Feasibility and Throughput Optimization}
\label{subsec:fixed_set_optimization}

Let \(z\in\{\mathrm{Sub},\mathrm{Ka}\}\) index the two RF
access links, with candidate user sets
\(\mathcal U_{\mathrm{Sub}}=\mathcal U\) and
\(\mathcal U_{\mathrm{Ka}}=\mathcal U_{\mathrm{Ka}}^{\mathrm{cand}}\),
ordered as specified in Section~III-B.
For link \(z\), let \(\mathcal A_z\subseteq\mathcal U_z\)
denote a fixed candidate subset and
\(\mathcal A_z^{(N)}\) the top-\(N\) prefix of
\(\mathcal U_z\), where \(N\) is an integer satisfying
\(0\leq N\leq|\mathcal U_z|\).
The corresponding admission set and its cardinality
determined in Section~III-B are denoted by
\(\mathcal U_z^\star\) and
\(N_z^\star=|\mathcal U_z^\star|\), respectively.
Let \(B_z\), \(P_z\), \(g_u^z\), and \(N_0^z\) denote the
bandwidth budget, transmit-power budget, channel power gain,
and noise power spectral density for link \(z\), respectively.
Thus,
\begin{equation*}
\begin{aligned}
&(B_z,P_z,g_u^z,N_0^z)\\
&=\begin{cases}
(B_{\mathrm{Sub}},P_{\mathrm{Sub}},
g_u^{\mathrm{Sub}},N_0^{\mathrm{Sub}}),
& z=\mathrm{Sub},\\
(B_{\mathrm{total}},P_{\mathrm{total}},
\bar{g}_u^{\mathrm{Ka}},N_0^{\mathrm{Ka}}),
& z=\mathrm{Ka}.
\end{cases}
\end{aligned}
\end{equation*}
The resource budgets and noise power spectral density
satisfy \(B_z>0\), \(P_z>0\), and \(N_0^z>0\).
For a fixed link \(z\), the per-user bandwidth and
transmit-power allocations are denoted by \(B_u\) and
\(p_u\), respectively, with the link superscripts omitted
for notational simplicity.

For \(B_u>0\) and \(p_u\geq0\), the generic access-rate function is
\begin{equation}
\mathcal R_u^z(B_u,p_u)
=
B_u
\log_2\!\left(
1+
\frac{
p_u g_u^z
}{
N_0^zB_u
}
\right).
\label{eq:III_generic_rate}
\end{equation}
Evaluated at the corresponding allocated resources,
\(\mathcal R_u^{\mathrm{Sub}}\) and \(\mathcal R_u^{\mathrm{Ka}}\)
recover the access rates \(R_u^{\mathrm{Sub}}\) and
\(R_u^{\mathrm{Ka}}\) in Sections~II-C and III-A, respectively.
For a fixed candidate set \(\mathcal A_z\), define the minimum
aggregate transmit power required to provide \(R_{\min}\) to all users
under the bandwidth budget \(B_z\) as
\begin{equation}
\begin{aligned}
P_{\min}^z(\mathcal A_z)
\triangleq
\min_{\{B_u,p_u\}}
\quad&
\sum_{u\in\mathcal A_z}p_u
\\
\mathrm{s.t.}\quad&
\mathcal R_u^z(B_u,p_u)
\geq
R_{\min},
\quad
\forall u\in\mathcal A_z,
\\
&
\sum_{u\in\mathcal A_z}B_u
\leq
B_z .
\end{aligned}
\label{eq:III_min_required_power}
\end{equation}
The minimization is over
\(B_u>0\) and \(p_u\geq0\) for \(u\in\mathcal A_z\), with
\(P_{\min}^z(\varnothing)=0\).
A candidate set containing a user with zero channel
power gain is infeasible for \(R_{\min}>0\).
For such a set, \(P_{\min}^z(\mathcal A_z)=+\infty\).

A fixed sub-6G candidate set is feasible if and only if
\begin{equation}
P_{\min}^{\mathrm{Sub}}
(\mathcal A_{\mathrm{Sub}})
\leq
P_{\mathrm{Sub}},
\qquad
|\mathcal A_{\mathrm{Sub}}|R_{\min}
\leq
C_0,
\label{eq:III_sub_feasibility}
\end{equation}
where the two conditions account for the access-side resources and
the FSO backhaul, respectively. For Ka-band access, feasibility is
characterized by
\begin{equation}
P_{\min}^{\mathrm{Ka}}
(\mathcal A_{\mathrm{Ka}})
\leq
P_{\mathrm{total}}.
\label{eq:III_ka_feasibility}
\end{equation}

After
\(\mathcal U_{\mathrm{Sub}}^\star\) and
\(\mathcal U_{\mathrm{Ka}}^\star\)
are fixed, the resource vectors
\(
\mathbf B^{\mathrm{Sub}},
\mathbf p^{\mathrm{Sub}},
\mathbf r^{\mathrm{Sub}},
\mathbf B^{\mathrm{Ka}},
\mathbf p^{\mathrm{Ka}}
\)
collect the corresponding per-user variables over the fixed admitted
sets. The third optimization problem reallocates these variables to
maximize the aggregate delivered throughput:
\begin{equation}
\mathcal P_3:\qquad
R_{\mathrm{sum}}^\star
=
\max_{\substack{
\mathbf B^{\mathrm{Sub}},\mathbf p^{\mathrm{Sub}},
\mathbf r^{\mathrm{Sub}}\\
\mathbf B^{\mathrm{Ka}},\mathbf p^{\mathrm{Ka}}
}}
R_{\mathrm{sum}}.
\label{eq:P_sum_rate}
\end{equation}
The maximization is subject to the fixed-set versions of the
applicable delivered-rate, QoS, bandwidth, transmit-power, and
FSO-backhaul constraints in Section~III-A.

The three optimization problems therefore follow
the prescribed sequential service priority
\[
N_{\mathrm{Sub}}
\;\succ\;
N_{\mathrm{Ka}}
\;\succ\;
R_{\mathrm{sum}}.
\]
Under the prescribed gain-priority policy, aggregate-throughput
maximization is performed only after both admission sets have been
fixed, thereby preserving the admission decisions and their
respective cardinalities.
\section{QoS-Aware Resource Optimization Framework}
\label{sec:qaro}

The QoS-Aware Resource Optimization (QARO) framework
sequentially solves the optimization problems formulated
in Section~III. Section~IV-A addresses the primary and complementary
admission problems, \(\mathcal P_1\) and \(\mathcal P_2\),
respectively. Once \(\mathcal U_{\mathrm{Sub}}^\star\) and
\(\mathcal U_{\mathrm{Ka}}^\star\) are fixed,
Sections~IV-B and IV-C solve the remaining
resource-allocation problem \(\mathcal P_3\)
through convex RF resource optimization and
backhaul-aware delivered-rate realization, respectively.
Finally, Section~IV-D analyzes the computational complexity
of QARO.

\subsection{Sequential QoS-Feasible Admission}
\label{subsec:qaro_admission}

The admission stage solves \(\mathcal P_1\) and \(\mathcal P_2\)
sequentially. For each RF access link, QARO first determines whether
a given user set can simultaneously satisfy the QoS requirement under
the available bandwidth and transmit-power budgets. It then
establishes a channel-gain dominance property showing that, for any
given cardinality, it is sufficient to test the users with the
largest channel gains. Since the feasibility of these gain-ordered
prefixes is monotone with respect to their cardinality, the maximum
feasible number of admitted users can be determined by bisection.
This procedure is first applied to the sub-6G candidates to solve
\(\mathcal P_1\), and is subsequently applied to the remaining
satellite-visible Ka-band candidates to solve \(\mathcal P_2\).

\subsubsection{QoS Feasibility of a Fixed User Set}

Consider a nonempty fixed user set \(\mathcal A_z\) with
\(g_u^z>0\) for all \(u\in\mathcal A_z\). The objective of this
step is to determine whether all users in \(\mathcal A_z\) can
simultaneously satisfy the QoS requirement under the available
bandwidth and transmit-power budgets. For a given positive bandwidth
allocation \(B_u\), the minimum transmit power required for user \(u\)
to achieve \(R_{\min}\) is obtained by inverting
\eqref{eq:III_generic_rate}:
\begin{equation}
p_{u,\min}^z(B_u)
=
\frac{N_0^zB_u}{g_u^z}
\left(
2^{R_{\min}/B_u}-1
\right).
\label{eq:qaro_target_power}
\end{equation}

Accordingly, the minimum aggregate transmit power required to support
all users in \(\mathcal A_z\) under the bandwidth budget \(B_z\) is
obtained from
\begin{equation}
\begin{aligned}
P_{\min}^z(\mathcal A_z)
=
\min_{\{B_u\}}
\quad&
\sum_{u\in\mathcal A_z}
p_{u,\min}^z(B_u)
\\
\mathrm{s.t.}\quad&
\sum_{u\in\mathcal A_z}B_u
\leq B_z ,
\end{aligned}
\label{eq:qaro_reduced_feasibility}
\end{equation}
where the minimization is over positive bandwidth allocations.

\begin{proposition}
\label{prop:qaro_fixed_rate_feasibility}
For any nonempty fixed user set \(\mathcal A_z\) with
\(g_u^z>0\) for all \(u\in\mathcal A_z\), the bandwidth,
transmit-power, and QoS constraints are feasible if and only if
\begin{equation}
P_{\min}^z(\mathcal A_z)
\leq P_z.
\label{eq:qaro_radio_feasibility_condition}
\end{equation}
Moreover, problem~\eqref{eq:qaro_reduced_feasibility} is strictly
convex and admits a unique optimal bandwidth allocation.
\end{proposition}

\noindent\textit{Proof:}
Define
\(
n_u^z=N_0^z/g_u^z
\).
Then
\[
p_{u,\min}^z(B_u)
=
n_u^zB_u
\left(
2^{R_{\min}/B_u}-1
\right),
\]
and its second derivative is
\begin{equation}
\frac{
\mathrm d^2 p_{u,\min}^z(B_u)
}{
\mathrm d B_u^2
}
=
n_u^z
\frac{
(R_{\min}\ln 2)^2
}{
B_u^3
}
2^{R_{\min}/B_u}
>0.
\label{eq:qaro_feasibility_second_derivative}
\end{equation}
Hence, each term
\(p_{u,\min}^z(B_u)\)
is strictly convex for positive \(B_u\), and therefore their sum is
strictly convex. Moreover,
\(p_{u,\min}^z(B_u)\) is strictly decreasing with \(B_u\), so the
aggregate-bandwidth constraint is active at the optimum. Since the
required power approaches infinity as \(B_u\) approaches zero, the
minimum is attained at a positive bandwidth allocation, and strict
convexity guarantees its uniqueness.

If
\(P_{\min}^z(\mathcal A_z)\leq P_z\), the optimizing bandwidths,
together with the powers obtained from
\eqref{eq:qaro_target_power}, satisfy
\(\mathcal R_u^z=R_{\min}\) for every
\(u\in\mathcal A_z\), while respecting both aggregate RF-resource
budgets. Hence, the fixed user set is feasible.

Conversely, consider any feasible allocation
\(\{B_u,p_u\}\). Since
\(p_{u,\min}^z(B_u)\) is the least transmit power required to
achieve \(R_{\min}\) at bandwidth \(B_u\),
\[
p_u
\geq
p_{u,\min}^z(B_u),
\qquad
\forall u\in\mathcal A_z.
\]
Therefore,
\[
P_{\min}^z(\mathcal A_z)
\leq
\sum_{u\in\mathcal A_z}p_u
\leq
P_z,
\]
which establishes the equivalence in
\eqref{eq:qaro_radio_feasibility_condition}.

Since \eqref{eq:qaro_reduced_feasibility} is strictly
convex and satisfies Slater's condition, its unique
optimum is characterized by the Karush--Kuhn--Tucker
(KKT) conditions
\cite[Sec.~5.5.3]{Boyd_ConvexOptimization}.
Let \(\lambda_{\mathrm F,z}>0\) denote the Lagrange multiplier associated
with the aggregate-bandwidth constraint of the fixed-set feasibility
problem. The stationarity condition for each
\(u\in\mathcal A_z\) is
\begin{equation}
\frac{
\mathrm d p_{u,\min}^z(B_u)
}{
\mathrm d B_u
}
+
\lambda_{\mathrm F,z}
=
0.
\label{eq:qaro_feasibility_kkt}
\end{equation}

For a given \(\lambda_{\mathrm F,z}\), strict convexity
yields a unique bandwidth response
\(B_u^{\mathrm F}(\lambda_{\mathrm F,z})\), obtained
by numerically solving \eqref{eq:qaro_feasibility_kkt},
where the superscript \(\mathrm F\) denotes the
feasibility stage. Since
\(B_u^{\mathrm F}(\lambda_{\mathrm F,z})\) decreases
monotonically with \(\lambda_{\mathrm F,z}\),
the multiplier is determined by an outer bisection
such that
\begin{equation}
\sum_{u\in\mathcal A_z}
B_u^{\mathrm F}(\lambda_{\mathrm F,z})
=
B_z.
\label{eq:qaro_feasibility_bandwidth_equality}
\end{equation}
The corresponding transmit powers follow from
\eqref{eq:qaro_target_power}, yielding
\(P_{\min}^z(\mathcal A_z)\).

For the primary sub-6G path, RF-resource feasibility must additionally
be compatible with the selected FSO-backhaul capacity. Therefore, a
fixed sub-6G user set can be admitted only if
\begin{equation}
|\mathcal A_{\mathrm{Sub}}|R_{\min}
\leq C_0.
\label{eq:qaro_sub_fixed_set_backhaul}
\end{equation}
No corresponding backhaul condition is required for direct Ka-band
access.

\subsubsection{Gain-Dominance Lemma and Maximum-Cardinality Search}

After establishing the QoS-feasibility test for a fixed user set, the
remaining task is to determine the largest feasible set without
enumerating all possible user combinations. To this end, QARO first
establishes a channel-gain dominance property that reduces the subset
search to gain-ordered prefixes.

\begin{lemma}
\label{lemma:qaro_gain_dominance}
Consider two candidate users \(i\) and \(j\) in \(\mathcal U_z\)
on the same RF access link with
\(
g_i^z\geq g_j^z
\).
Replacing a selected user \(j\) in a feasible user set
by an unselected candidate user \(i\) preserves feasibility
without changing the set cardinality.
Consequently, if any feasible user subset of cardinality
\(N\) exists, the top-\(N\) gain-ordered prefix is also feasible.
\end{lemma}

\noindent\textit{Proof:}
Suppose that user \(j\) is supported by the resource pair
\((B_j,p_j)\). Since
\begin{equation}
\mathcal R_i^z(B_j,p_j)
\geq
\mathcal R_j^z(B_j,p_j)
\label{eq:qaro_gain_dominance_rate}
\end{equation}
whenever
\(g_i^z\geq g_j^z\), assigning the same bandwidth and
transmit power to user \(i\) cannot violate the QoS requirement.
The allocations of all other users remain unchanged, so neither the
aggregate bandwidth nor the aggregate transmit power is increased.

For the sub-6G path, replacing one user by another also leaves the
set cardinality unchanged and therefore does not tighten the
backhaul condition in
\eqref{eq:qaro_sub_fixed_set_backhaul}. Repeatedly replacing weaker
selected users by stronger unselected users consequently yields the
top-\(N\) gain-ordered prefix without destroying feasibility.

Lemma~\ref{lemma:qaro_gain_dominance} eliminates the need to examine
different user subsets of the same cardinality. For any trial
cardinality \(N\), only the corresponding top-\(N\) gain-ordered
prefix needs to be tested. Moreover, removing users from a feasible
prefix preserves the feasibility of all retained users while reducing
the aggregate resource requirements. Hence, if the top-\(N\) prefix
is feasible, every smaller prefix is also feasible. The feasibility
of the ordered prefixes is therefore monotone in \(N\), which enables
a bisection search for the maximum feasible cardinality.

For primary sub-6G admission, the selected FSO-backhaul capacity
further limits the search interval to
\begin{equation}
N_{\max}^{\mathrm{Sub}}
=
\min
\left\{
|\mathcal U|,
\left\lfloor
\frac{C_0}{R_{\min}}
\right\rfloor
\right\}.
\label{eq:qaro_sub_cardinality_bound}
\end{equation}
For complementary Ka-band admission, the corresponding upper bound is
\begin{equation}
N_{\max}^{\mathrm{Ka}}
=
\left|
\mathcal U_{\mathrm{Ka}}^{\mathrm{cand}}
\right|.
\label{eq:qaro_ka_cardinality_bound}
\end{equation}
Write \(N_{\max}^z\) for the corresponding bound for link \(z\).

For a trial cardinality \(N\), QARO constructs the corresponding
top-\(N\) gain-ordered prefix. If all users in the prefix have
positive channel gains, \(P_{\min}^z\) is evaluated from
\eqref{eq:qaro_reduced_feasibility}. Otherwise,
\(P_{\min}^z=+\infty\), as specified in Section~III-C.
Feasibility requires \(P_{\min}^z\leq P_z\) for both RF
access links, with \eqref{eq:qaro_sub_fixed_set_backhaul}
imposing an additional constraint on sub-6G admission.
The resulting bisection procedure is summarized in
Algorithm~\ref{alg:qaro_admission}.

\begin{algorithm}[t]
\caption{Gain-Ordered QoS-Feasible Admission Search}
\label{alg:qaro_admission}
\begin{algorithmic}[1]
\STATE \textbf{Input:}
RF access link \(z\), gain-ordered candidate set
\(\mathcal U_z\), and a cardinality upper bound \(N_{\max}^z\).
\STATE
\(N_{\mathrm{lo}}\gets0\),
\(N_{\mathrm{hi}}\gets
\min\{N_{\max}^z,|\mathcal U_z|\}\).
\WHILE{\(N_{\mathrm{lo}}<N_{\mathrm{hi}}\)}
    \STATE
    \(N_{\mathrm{mid}}
    \gets
    \left\lfloor
    (N_{\mathrm{lo}}+N_{\mathrm{hi}}+1)/2
    \right\rfloor\).
    \STATE Construct the top-\(N_{\mathrm{mid}}\) prefix
    \(\mathcal A_z^{(N_{\mathrm{mid}})}\).
    \STATE Evaluate
    \(P_{\min}^z(\mathcal A_z^{(N_{\mathrm{mid}})})\)
    according to the preceding feasibility procedure.
    \IF{the trial prefix satisfies the corresponding feasibility
    conditions}
        \STATE
        \(N_{\mathrm{lo}}\gets N_{\mathrm{mid}}\).
    \ELSE
        \STATE
        \(N_{\mathrm{hi}}\gets N_{\mathrm{mid}}-1\).
    \ENDIF
\ENDWHILE
\STATE
\(N_z^\star\gets N_{\mathrm{lo}}\) and
\(\mathcal U_z^\star
\gets\mathcal A_z^{(N_z^\star)}\).
\STATE \textbf{return}
optimal cardinality \(N_z^\star\) and corresponding admitted-user set \(\mathcal U_z^\star\).
\end{algorithmic}
\end{algorithm}

Algorithm~\ref{alg:qaro_admission} is first applied to the
gain-ordered sub-6G candidate set to solve \(\mathcal P_1\).
After
\(\mathcal U_{\mathrm{Sub}}^\star\) is fixed,
\(\mathcal U_{\mathrm{Ka}}^{\mathrm{cand}}\) is formed from the
remaining satellite-visible users according to
\eqref{eq:III_ka_candidate_set}. The Ka-band candidates are then
ordered according to their serving-link gains, and the same
maximum-cardinality search determines
\(\mathcal U_{\mathrm{Ka}}^\star\), thereby solving
\(\mathcal P_2\).

\subsection{Convex Post-Admission Resource Optimization}
\label{subsec:qaro_post_admission}

Section~IV-A determines the maximum-cardinality
QoS-feasible admission sets
\(\mathcal U_{\mathrm{Sub}}^\star\) and
\(\mathcal U_{\mathrm{Ka}}^\star\) sequentially
under the prescribed gain-priority policy. The resource allocations obtained during the admission searches establish the feasibility of the trial user sets and provide feasible initial allocations for subsequent resource optimization. Once both admission sets are
fixed, QARO proceeds to \(\mathcal P_3\), where the bandwidth and
transmit-power resources are jointly re-optimized to maximize the
aggregate delivered throughput while preserving the QoS requirement
of every admitted user.

\begin{proposition}
\label{prop:qaro_fixed_set_convexity}
For the admission sets
\(\mathcal U_{\mathrm{Sub}}^\star\) and
\(\mathcal U_{\mathrm{Ka}}^\star\)
determined in Section~IV-A and the given slot-wise channel gains
\(g_u^z\), problem \(\mathcal P_3\) is a convex optimization
problem.
\end{proposition}

\noindent\textit{Proof:}
From \eqref{eq:III_generic_rate}, for any given
\(g_u^z>0\), the RF access rate
\(\mathcal R_u^z(B_u,p_u)\) is jointly concave in
\((B_u,p_u)\), since it is the perspective of the concave function
\(\log_2(1+ax)\), \(a>0\)
\cite[Sec.~3.2.6]{Boyd_ConvexOptimization}.

For the sub-6G component,
\(r_u^{\mathrm{Sub}}
\leq
\mathcal R_u^{\mathrm{Sub}}
(B_u^{\mathrm{Sub}},p_u^{\mathrm{Sub}})\)
defines the hypograph of a concave function and therefore a convex
feasible set. The minimum delivered-rate, aggregate-bandwidth,
aggregate transmit-power, and FSO-backhaul constraints are affine in
the remaining optimization variables.

For the Ka-band component,
\(\mathcal R_u^{\mathrm{Ka}}
(B_u^{\mathrm{Ka}},p_u^{\mathrm{Ka}})
\geq R_{\min}\)
defines a convex superlevel set. The aggregate-bandwidth and
aggregate transmit-power constraints are affine. Finally, the
objective of \(\mathcal P_3\) is the sum of linear sub-6G
delivered-rate terms and concave Ka-band access-rate terms, and is
therefore concave. Hence, \(\mathcal P_3\) is a convex optimization
problem.

Since the sub-6G and Ka-band access links have separate bandwidth and
transmit-power budgets, their RF resource allocations can be optimized
independently once the corresponding admission sets are fixed. Using
the RF access link index \(z\) defined in Section~III-C, let
\(R_{\mathrm{acc},z}^{\star}\) denote the maximum aggregate RF
access rate for the fixed admitted-user set \(\mathcal U_z^\star\).
Consider
\begin{subequations}
\label{eq:qaro_access_problem}
\begin{align}
R_{\mathrm{acc},z}^{\star}
=
\max_{\{B_u,p_u\}}
\quad&
\sum_{u\in\mathcal U_z^\star}
\mathcal R_u^z(B_u,p_u),
\label{eq:qaro_access_objective}
\\
\mathrm{s.t.}\quad&
\mathcal R_u^z(B_u,p_u)
\geq R_{\min},
\quad
\forall u\in\mathcal U_z^\star,
\label{eq:qaro_access_qos}
\\
&
\sum_{u\in\mathcal U_z^\star}B_u
\leq B_z,
\label{eq:qaro_access_bw}
\\
&
\sum_{u\in\mathcal U_z^\star}p_u
\leq P_z.
\label{eq:qaro_access_power}
\end{align}
\end{subequations}
For the direct Ka-band access link, the optimized RF access rates are
delivered directly because no additional backhaul constraint is
involved. Hence,
\begin{equation}
R_{\mathrm{Ka,sum}}^\star
=
R_{\mathrm{acc},\mathrm{Ka}}^\star.
\label{eq:qaro_ka_delivered_sum_rate}
\end{equation}

For the sub-6G access link, the aggregate delivered rate is
additionally limited by the selected FSO-backhaul capacity \(C_0\).
Since the admission procedure in Section~IV-A guarantees
\(
N_{\mathrm{Sub}}^\star R_{\min}\leq C_0
\),
the maximum aggregate primary-path delivered rate is
\begin{equation}
R_{\mathrm{Sub,sum}}^\star
=
\min
\left\{
R_{\mathrm{acc},\mathrm{Sub}}^\star,
C_0
\right\}.
\label{eq:qaro_sub_delivered_sum_rate}
\end{equation}
For the fixed admitted user set, the backhaul-aware
rate realization in Section~IV-C attains the smaller
of the aggregate air-interface rate and the available
backhaul capacity while preserving the minimum-rate
requirement of each admitted user. Since this minimum
is non-decreasing in the aggregate air-interface rate,
maximizing the latter is sufficient for maximizing
the aggregate primary-path delivered throughput. If
\(R_{\mathrm{acc},\mathrm{Sub}}^\star\leq C_0\),
the optimized air-interface rates can be delivered directly.
Otherwise, the FSO backhaul becomes binding and the aggregate
delivered rate is limited to \(C_0\). The corresponding per-user
delivered-rate realization is specified in Section~IV-C.

By Proposition~\ref{prop:qaro_fixed_set_convexity}, each fixed-set problem in \eqref{eq:qaro_access_problem} is convex and can therefore be solved using standard convex optimization techniques without resorting to alternating bandwidth and power updates. Sequential quadratic programming (SQP) is employed to jointly optimize the bandwidth and transmit-power variables. Let \(\{(B_u^\star,p_u^\star)\}_{u\in\mathcal U_z^\star}\) denote the resulting resource allocation for access link \(z\), and define
\begin{equation}
\widehat R_u^z
=
\mathcal R_u^z
\left(
B_u^\star,p_u^\star
\right).
\label{eq:qaro_optimized_access_rate}
\end{equation}
For the Ka-band access link, the optimized air-interface rates are
delivered directly, whereas the optimized sub-6G air-interface rates
\(\widehat R_u^{\mathrm{Sub}}\) are passed to Section~IV-C for
backhaul-aware delivered-rate realization.

\subsection{Backhaul-Aware Delivered-Rate Realization}
\label{subsec:qaro_backhaul_mapping}

For the current slot, the optimized sub-6G air-interface rates
\(\widehat R_u^{\mathrm{Sub}}\) from Section~IV-B are mapped to
delivered rates under the
selected FSO backhaul capacity \(C_0\), defined in
\eqref{eq:selected_backhaul_capacity}.

QARO realizes the sub-6G delivered rates by preserving the QoS floor
and scaling only the rate surplus above \(R_{\min}\):
\begin{equation}
r_u^{\mathrm{Sub},\star}
=
R_{\min}
+
\alpha_{\mathrm{bh}}
\left(
\widehat R_u^{\mathrm{Sub}}
-
R_{\min}
\right),
\qquad
u\in\mathcal U_{\mathrm{Sub}}^\star,
\label{eq:qaro_backhaul_mapping}
\end{equation}
where
\begin{equation}
\alpha_{\mathrm{bh}}
=
\begin{cases}
1,
&
\displaystyle
\sum_{v\in\mathcal U_{\mathrm{Sub}}^\star}
\widehat R_v^{\mathrm{Sub}}
\leq C_0,
\\[2.5mm]
\displaystyle
\frac{
C_0-N_{\mathrm{Sub}}^\star R_{\min}
}{
\displaystyle
\sum_{v\in\mathcal U_{\mathrm{Sub}}^\star}
\left(
\widehat R_v^{\mathrm{Sub}}-R_{\min}
\right)
},
&
\displaystyle
\sum_{v\in\mathcal U_{\mathrm{Sub}}^\star}
\widehat R_v^{\mathrm{Sub}}
>C_0.
\end{cases}
\label{eq:qaro_backhaul_scaling}
\end{equation}

In the first case, the FSO backhaul can accommodate
the aggregate air-interface rate, and the optimized
rates are delivered without modification. Otherwise,
multiple feasible per-user delivered-rate allocations
may attain the same optimal aggregate throughput \(C_0\).
For a given optimized RF rate allocation, the second
branch of \eqref{eq:qaro_backhaul_scaling} provides a
deterministic realization by proportionally scaling
each user's rate surplus above \(R_{\min}\).

The admission condition
\(N_{\mathrm{Sub}}^\star R_{\min}\leq C_0\)
ensures that the numerator is non-negative. In the
backhaul-limited case, the denominator satisfies
\[
\sum_{v\in\mathcal{U}_{\mathrm{Sub}}^\star}
(\hat R_v^{\mathrm{Sub}}-R_{\min})
>
C_0-N_{\mathrm{Sub}}^\star R_{\min}
\geq 0,
\]
which ensures that \(0\leq\alpha_{\mathrm{bh}}<1\). 

Consequently,
\[
R_{\min}
\leq
r_u^{\mathrm{Sub},\star}
\leq
\widehat R_u^{\mathrm{Sub}},
\qquad
u\in\mathcal U_{\mathrm{Sub}}^\star,
\]
and
\begin{equation}
\sum_{u\in\mathcal U_{\mathrm{Sub}}^\star}
r_u^{\mathrm{Sub},\star}
=
\min
\left\{
\sum_{u\in\mathcal U_{\mathrm{Sub}}^\star}
\widehat R_u^{\mathrm{Sub}},
C_0
\right\}.
\label{eq:qaro_realized_sub_sum_rate}
\end{equation}
Hence, the mapping preserves the QoS requirement of every admitted sub-6G user while attaining the maximum aggregate delivered throughput supported by the resulting RF allocation and the available FSO backhaul capacity.

\subsection{Computational Complexity}
\label{subsec:qaro_complexity}

We finally characterize the slot-wise computational complexity of
QARO. Empty candidate sets return empty admission results without
admission search, and post-admission optimization is skipped for
empty admitted-user sets. These cases require only constant-time
checks; their terms in the asymptotic expressions below are defined
as zero, without evaluating logarithms at zero.
For access link \(z\) with a nonempty candidate set, gain ordering requires
\(\mathcal O(|\mathcal U_z|\log|\mathcal U_z|)\) operations. The
cardinality bisection invokes at most
\(\lceil\log_2(N_{\max}^z+1)\rceil\)
fixed-set feasibility evaluations.

Let \(I_\lambda\) and \(I_B\) denote the maximum numbers of scalar iterations required for determining the bandwidth multiplier \(\lambda_{F,z}\) and the corresponding per-user bandwidth responses, respectively.
Since a trial set contains at most \(|\mathcal U_z|\) users, one
fixed-set feasibility evaluation requires
\(\mathcal O(|\mathcal U_z|I_\lambda I_B)\) operations. Hence, the
admission-search complexity for access link \(z\) is
\begin{equation}
\begin{aligned}
\mathcal C_{\mathrm{adm},z}
=
\mathcal O\Big(
&|\mathcal U_z|\log|\mathcal U_z|
\\[-1mm]
&+
|\mathcal U_z|I_\lambda I_B
\left\lceil
\log_2\!\left(N_{\max}^z+1\right)
\right\rceil
\Big).
\end{aligned}
\label{eq:qaro_admission_complexity}
\end{equation}

For fixed numerical tolerances and bounded scalar-search intervals,
\(I_\lambda\) and \(I_B\) do not scale with the number of candidate
users. Moreover,
\(N_{\max}^z\leq|\mathcal U_z|\).
Therefore, the QARO admission search on each access link scales as
\begin{equation}
\mathcal C_{\mathrm{adm},z}
=
\mathcal O\!\left(
|\mathcal U_z|\log|\mathcal U_z|
\right).
\label{eq:qaro_admission_scaling}
\end{equation}

After admission, SQP is employed to solve the fixed-set resource-allocation problems in \eqref{eq:qaro_access_problem} when numerical optimization is required. Let \(\mathcal C_{\mathrm{sol}}(N_z^\star,\epsilon)\) denote the
solver-dependent computational cost for \(N_z^\star\)
admitted users under a prescribed numerical tolerance
\(\epsilon\).

The backhaul-aware delivered-rate realization requires only a linear
pass over the admitted sub-6G users and therefore has complexity
\(\mathcal O(N_{\mathrm{Sub}}^\star)\). Since
\(N_{\mathrm{Sub}}^\star\leq|\mathcal U_{\mathrm{Sub}}|\), this
linear term is asymptotically dominated by the sub-6G admission-search
complexity
\(\mathcal O(|\mathcal U_{\mathrm{Sub}}|
\log|\mathcal U_{\mathrm{Sub}}|)\).

With the summations below taken over
\(z\in\{\mathrm{Sub},\mathrm{Ka}\}\), the overall slot-wise
computational complexity can therefore be expressed as
\begin{equation}
\begin{aligned}
\mathcal C_{\mathrm{QARO}}
=
&\;
\mathcal O\!\left(
\sum_z
|\mathcal U_z|\log|\mathcal U_z|
\right)
\\
&+
\sum_z
\mathcal C_{\mathrm{sol}}
\left(
N_z^\star,\epsilon
\right).
\end{aligned}
\label{eq:qaro_total_complexity}
\end{equation}
Thus, the QARO-specific admission search exhibits
\(\mathcal O(|\mathcal U_z|\log|\mathcal U_z|)\) scaling on each
access link, while the remaining computational cost is determined by
the two fixed-set convex resource-allocation problems.
\section{Simulation Results and Discussion}
\label{sec:simulation_results}
\subsection{Simulation Setup}

The simulations follow the system and channel models
established in Section~II. The optical gateway is located
in Edinburgh, U.K., at \(55.9533^\circ\) N and
\(3.1883^\circ\) W. The baseline system configuration
comprises 16 HAPs and five sub-6G APs.
The simulation parameters are summarized in
Tables~\ref{tab:geom_fso_atm} and
\ref{tab:sim_rf_params}. The simulations cover the entire
month of January 2026 with hourly time slots, and the
system-level results are averaged over
\(M_{\mathrm{MC}}=50\) Monte Carlo realizations.
The cloud attenuation characteristics and the impact
of HAP diversity on backhaul reliability are examined
before the system-level performance evaluation.

\begin{table}[t]
\caption{Baseline geometry, FSO, atmospheric, and cloud parameters.}
\label{tab:geom_fso_atm}
\centering
\footnotesize
\renewcommand{\arraystretch}{1.05}
\setlength{\tabcolsep}{2.5pt}
\begin{threeparttable}
\begin{tabular}{@{}p{4.5cm} p{1.00cm} p{2.5cm}@{}}
\toprule
\textbf{Parameter} & \textbf{Symbol} & \textbf{Value} \\
\midrule

\multicolumn{3}{@{}l}{\textit{Geometry}} \\
Earth radius & $R_{\mathrm{e}}$ & $6371~\mathrm{km}$ \\
Satellite altitude & $H_{\mathrm{Sat}}$ & $600~\mathrm{km}$ \\
HAP altitude & $H_{\mathrm{HAP}}$ & $20~\mathrm{km}$ \\
Number of HAPs & $M_H$ & $16$ \\
Gateway altitude & $H_G$ & $50~\mathrm{m}$ \\
Inclination angle & \(\gamma\) & $70^\circ$ \\
Number of orbital planes & $P$ & $6$ \\
Satellites per plane & $S$ & $8$ \\
Walker phase factor & $F$ & $1$ \\
Elevation threshold & $\theta_{\mathrm{th}}$ & $15^\circ$ \\

\addlinespace[2pt]
\multicolumn{3}{@{}l}{\textit{FSO link}} \\
Optical wavelength & $\lambda_o$ & $1550~\mathrm{nm}$ \\
Optical bandwidth & $W_o$ & $500~\mathrm{MHz}$ \\
Optical transmit power & $P_t$ & $23~\mathrm{dBm}$ \\
Optical receiver noise variance & $\sigma_o^2$ & $10^{-14}~\mathrm{A^2}$ \\
Photodetector responsivity & $\rho$ & $0.5~\mathrm{A/W}$ \\
Satellite transmit aperture & $D_{\mathrm{SAT}}^{\mathrm{tx}}$ & $5~\mathrm{cm}$ \\
HAP transmit aperture & $D_{\mathrm{HAP}}^{\mathrm{tx}}$ & $10~\mathrm{cm}$ \\
HAP receive aperture & $D_{\mathrm{HAP}}^{\mathrm{rx}}$ & $10~\mathrm{cm}$ \\
Gateway receive aperture & $D_{\mathrm{G}}^{\mathrm{rx}}$ & $20~\mathrm{cm}$ \\
Pointing-jitter component standard deviation
& $\sigma_s$ & $0.30~\mathrm{m}$ \\

\addlinespace[2pt]
\multicolumn{3}{@{}l}{\textit{Atmospheric and cloud parameters}} \\
Wind speed & $V_{\mathrm{wind}}$ & $21~\mathrm{m/s}$ \\
Nominal ground-level refractive-index structure parameter
& $C_n^2(0)$ & $1.7\times10^{-14}~\mathrm{m}^{-2/3}$ \\
Mean cloud-droplet radius & $a_c$ & $3.33~\mu\mathrm{m}$ \\
Cloud-layer thickness & $\Delta H$ & $0.4~\mathrm{km}$ \\
\bottomrule
\end{tabular}
\end{threeparttable}
\end{table}

\begin{table}[t]
\caption{Simulation and RF access parameters of the considered NTN system.}
\label{tab:sim_rf_params}
\centering
\footnotesize
\renewcommand{\arraystretch}{1.05}
\setlength{\tabcolsep}{2.5pt}
\begin{threeparttable}
\begin{tabular}{@{}p{4cm} p{0.90cm} p{3.1cm}@{}}
\toprule
\textbf{Parameter} & \textbf{Symbol} & \textbf{Value} \\
\midrule

\multicolumn{3}{@{}l}{\textit{Scenario and timing}} \\
Service-area diameter & $L$ & $25~\mathrm{km}$ \\
Number of users & $U$ & $200$ \\
Number of hourly slots & $K$ & $744$ \\
Slot duration & $\Delta t$ & $3600~\mathrm{s}$ \\
Intra-slot sampling interval & $\Delta t_{\mathrm{sub}}$ & $10~\mathrm{s}$ \\
Monte Carlo realizations & $M_{\mathrm{MC}}$ & $50$ \\
Minimum admitted-user rate & \(R_{\min}\) & \(10~\mathrm{Mbps}\) \\

\addlinespace[2pt]
\multicolumn{3}{@{}l}{\textit{sub-6G access}} \\
Carrier frequency & $f_{\mathrm{Sub}}$ & $3.5~\mathrm{GHz}$ \\
Bandwidth & $B_{\mathrm{Sub}}$ & $100~\mathrm{MHz}$ \\
Transmit power & $P_{\mathrm{Sub}}$ & $40~\mathrm{W}$ \\
Noise figure & $\mathrm{NF}_{\mathrm{Sub}}$ & $5~\mathrm{dB}$ \\
Shadow-fading standard deviation
& $\sigma_{\mathrm{SF}}^{\mathrm{Sub}}$ & $8~\mathrm{dB}$ \\
sub-6G access-point antenna gain & $G_t^{\mathrm{Sub}}$ & $25~\mathrm{dBi}$ \\
AP antenna height & $H_{\mathrm{AP}}$ & $35~\mathrm{m}$ \\
User-terminal antenna height & $H_{\mathrm{UT}}$ & $1.5~\mathrm{m}$ \\
Average building height & $H_{\mathrm{B}}$ & $5~\mathrm{m}$ \\
Average street width & $W_{\mathrm{S}}$ & $20~\mathrm{m}$ \\
User antenna gain & $G_r^{\mathrm{Sub}}$ & $34.2~\mathrm{dBi}$ \\

\addlinespace[2pt]
\multicolumn{3}{@{}l}{\textit{Ka-band access}} \\
Carrier frequency & $f_{\mathrm{Ka}}$ & $20~\mathrm{GHz}$ \\
Total bandwidth pool & $B_{\mathrm{total}}$ & $150~\mathrm{MHz}$ \\
Total power pool & $P_{\mathrm{total}}$ & $20~\mathrm{W}$ \\
Noise figure & $\mathrm{NF}_{\mathrm{Ka}}$ & $5~\mathrm{dB}$ \\
Satellite transmit gain & $G_t^{\mathrm{Ka}}$ & $33.13~\mathrm{dBi}$ \\
User receive gain & $G_r^{\mathrm{Ka}}$ & $34.2~\mathrm{dBi}$ \\
Shadow-fading standard deviation & $\sigma_{\mathrm{SF}}$ & $1~\mathrm{dB}$ \\
Gaseous loss & $PL_{\mathrm{gas}}$ & $2~\mathrm{dB}$ \\
Scintillation loss & $PL_{\mathrm{sc}}$ & $3~\mathrm{dB}$ \\
Cloud attenuation coefficient
& $K_l$ & $0.37~\mathrm{dB\,km^{-1}/(g\,m^{-3})}$ \\
\bottomrule
\end{tabular}
\end{threeparttable}
\end{table}

\subsubsection{Cloud Data and Attenuation Characterization}

The cloud data are obtained from the ERA5 hourly pressure-level
reanalysis dataset provided through the Copernicus Climate Change
Service Climate Data Store~\cite{ERA5_PressureLevels}. Cloud liquid
water content data from a representative grid cell over Edinburgh,
U.K., in January 2026 are used with an hourly temporal resolution
and a horizontal resolution of \(0.25^\circ\times0.25^\circ\).
The vertical cloud profile is characterized using six pressure
levels (\(M=6\)) spanning 750--1000~hPa, approximated by layers
of uniform thickness. The vertical FSO and Ka-band cloud
attenuation is evaluated according to
\eqref{eq:cloud_attenuation} and \eqref{eq:ka_cloud}, respectively.

\begin{figure}[t]
    \centering
    \includegraphics[width=\linewidth]{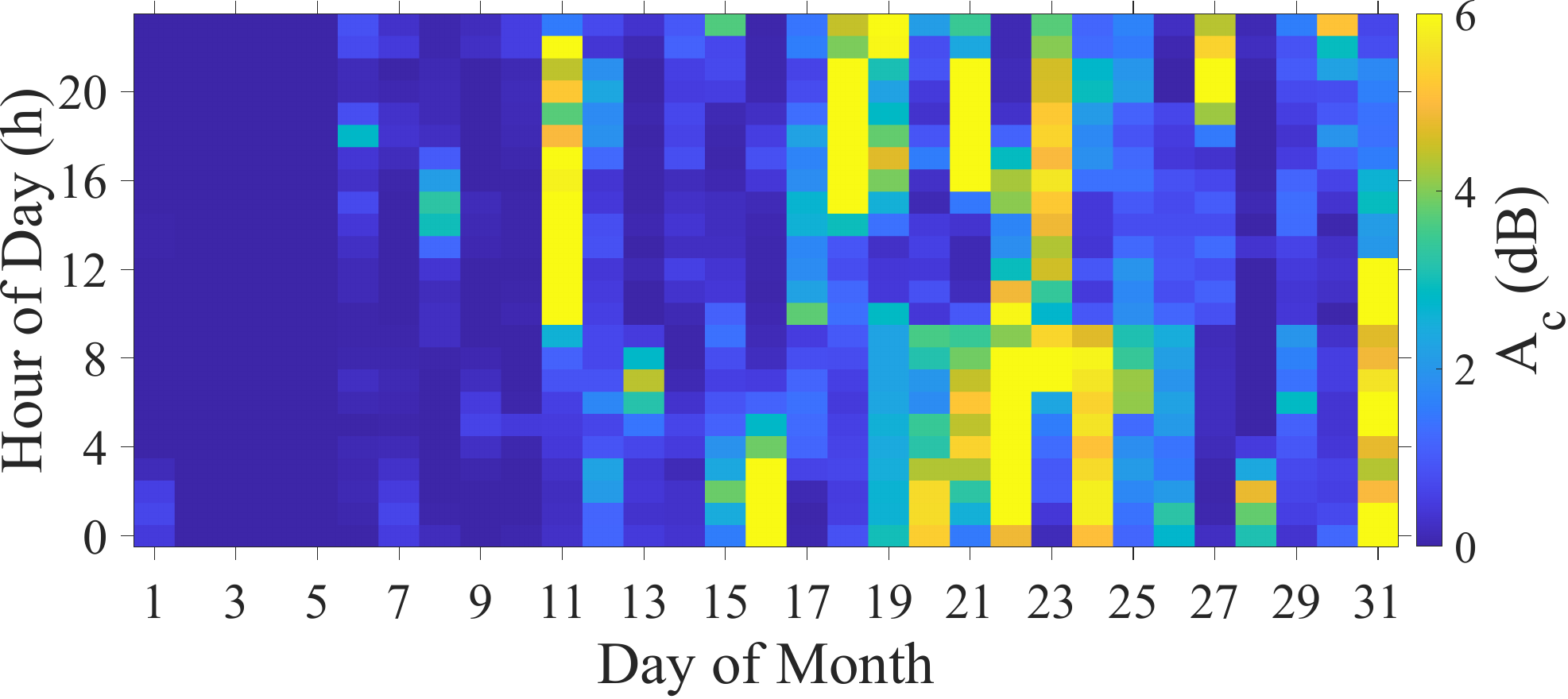}
    \caption{Hourly FSO cloud attenuation over Edinburgh,
    U.K., in January 2026.}
    \label{Ac_Hotmap}
\end{figure}

\begin{figure}[t]
    \centering
    \subfloat[FSO cloud attenuation.\label{FSO_Ac}]{
        \includegraphics[width=0.47\columnwidth,keepaspectratio]
        {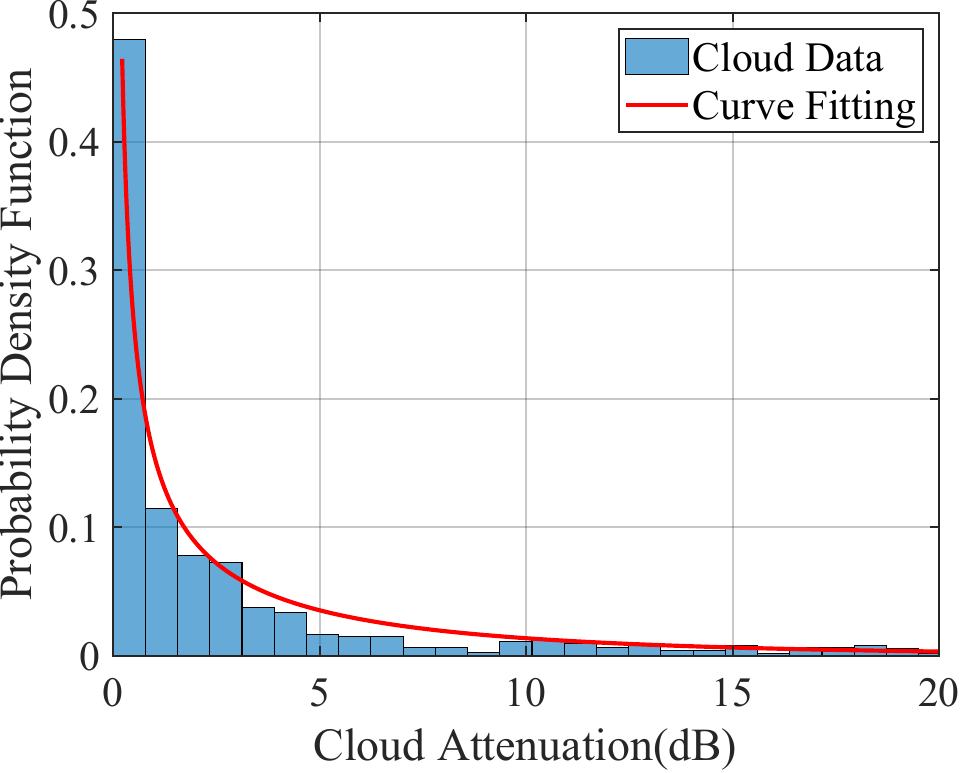}
    }
    \hfill
    \subfloat[Ka-band cloud attenuation.\label{Ka_Ac}]{
        \includegraphics[width=0.47\columnwidth,keepaspectratio]
        {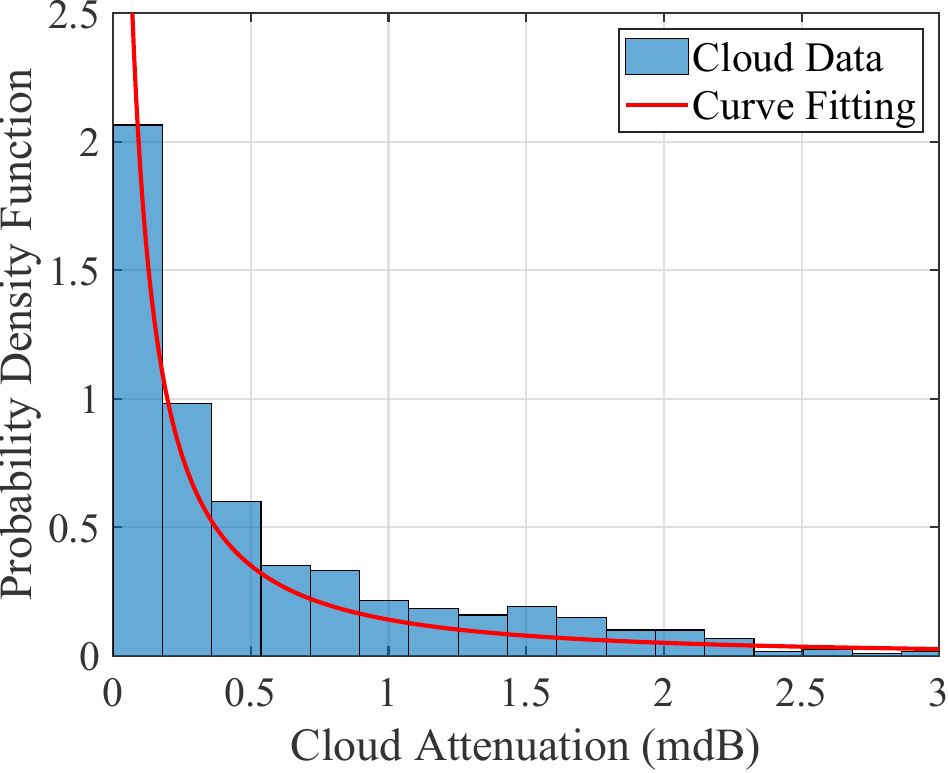}
    }
    \caption{Empirical distributions and lognormal fits
    of cloud attenuation in January 2026:
    (a) FSO backhaul and (b) direct Ka-band access.}
    \label{fig_cloud_fitting}
\end{figure}

Fig.~\ref{Ac_Hotmap} illustrates the substantial temporal variation
in FSO cloud attenuation over the considered month. Using the hourly cloud attenuation samples collected
throughout January 2026,
Fig.~\ref{fig_cloud_fitting} presents the empirical distributions
of FSO and Ka-band cloud attenuation together with their lognormal
fits. The lognormal fits are obtained from the positive
attenuation samples, with the probability of zero
cloud attenuation treated separately. Despite being derived from the same cloud dataset, the two
distributions exhibit markedly different attenuation ranges and
fitted parameter values due to the different optical and RF
propagation characteristics. The fitted FSO distribution, together with the probability
of zero cloud attenuation, provides a common statistical
basis for modeling cloud attenuation across the SG and
HG links.

\subsubsection{HAP-Diversity Configuration}

\begin{figure}[t]
    \centering
    \includegraphics[
        width=\columnwidth,
        trim={1.7cm 8.3cm 2.4cm 8.9cm},
        clip
    ]{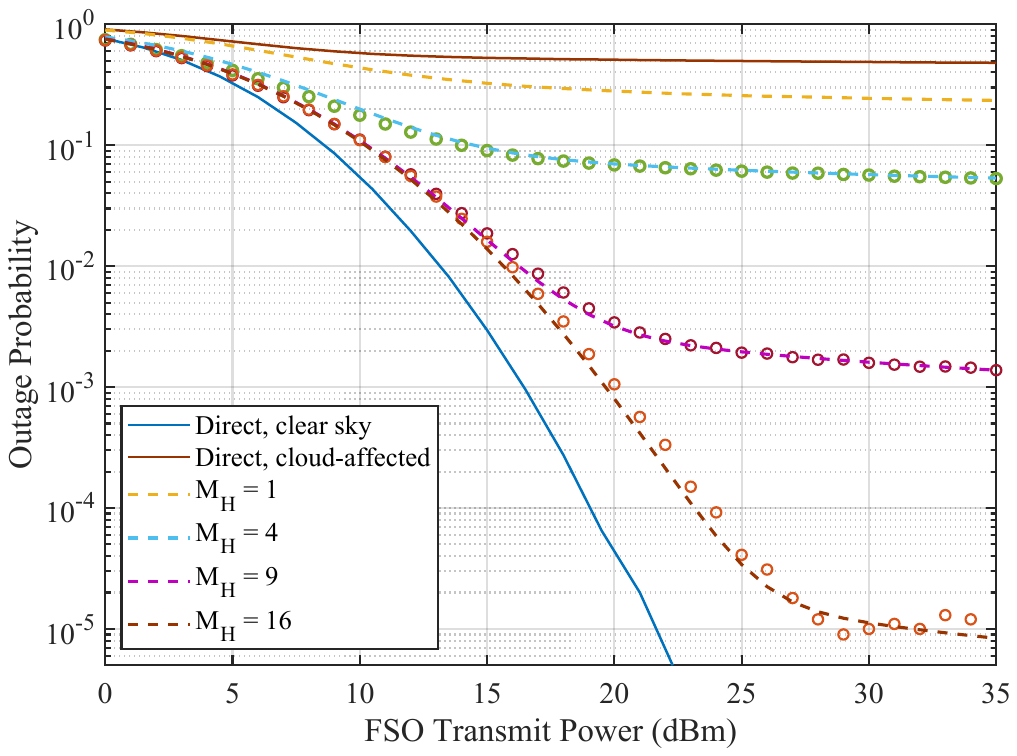}
    \caption{FSO backhaul outage probability versus
    transmit power under different HAP-diversity
    configurations.}
    \label{fig:hap_diversity}
\end{figure}

The HAP-diversity backhaul scheme considered in our previous
work~\cite{11443123} is retained in the present system to provide
spatially separated reflected-route alternatives for the FSO backhaul,
thereby improving the backhaul reliability supporting the primary
FSO-backhauled sub-6G service path. An FSO backhaul outage is declared when the instantaneous
signal-to-noise ratio (SNR) of the selected backhaul route
falls below the threshold corresponding to a target
bit-error rate (BER) of \(10^{-3}\). To determine the HAP configuration used in the system
evaluation, the backhaul outage performance is evaluated
for \(M_H=1,4,9,\) and \(16\), corresponding to
\(1\times1\), \(2\times2\), \(3\times3\), and
\(4\times4\) latitude--longitude grids centered on the
gateway, respectively. For the multi-HAP configurations, an angular spacing
of \(0.75^\circ\) is maintained between adjacent grid
points in both latitude and longitude. The results
are compared with the clear-sky and cloud-affected
direct-route references in Fig.~\ref{fig:hap_diversity}.

Compared with the cloud-affected direct route, the HAP-assisted
reflected routes significantly improve backhaul reliability through
spatial diversity, although the additional gain becomes progressively
smaller as more HAPs are introduced. Based on these results, a 16-HAP deployment is adopted
for the subsequent system-level performance evaluation. Despite this improvement, a noticeable gap
from the clear-sky reference remains, indicating that the available
FSO backhaul capacity can still be severely constrained during periods
of strong cloud attenuation. Moreover, this gain can be expected when the dominant cloud attenuation occurs in elevated layers, while attenuation from fog and optically thick near-ground cloud is negligible. This motivates backhaul-aware user
admission and access-resource allocation so that the limited available
resources can support more users while satisfying their QoS
requirements.

\subsection{Performance Evaluation}

The performance of the proposed QARO framework is evaluated against two benchmark schemes in terms of user throughput and QoS-constrained service provision. The impact of varying user populations and service-area diameters is further investigated.

\subsubsection{Benchmark Schemes}

The proposed QARO framework is compared with Equal Allocation (EA) and Proportional Fairness Allocation (PFA). All three schemes are evaluated under identical channel realizations, satellite visibility conditions, bandwidth and transmit-power budgets, and instantaneous FSO backhaul capacities. Both benchmarks adopt the same primary--complementary
service policy and Ka-band satellite selection rule as QARO.

EA estimates the target admission cardinality for each access link based on the average spectral efficiency of its candidate users, with sub-6G admission additionally limited by the available FSO backhaul capacity. Candidates are ranked in descending order of channel gain
and selected up to the estimated admission cardinality.
The available bandwidth and transmit power are then
equally divided among the selected users. When the aggregate sub-6G access rate exceeds the backhaul capacity, the individual rates are proportionally reduced.

PFA constructs its admission sets based on the estimated
bandwidth required by each candidate to achieve \(R_{\min}\),
assuming a common power spectral density across users.
Candidates are ranked in ascending order of their estimated
bandwidth demand and selected within 90\% of the available
bandwidth budget. Sub-6G admission is additionally limited
to 90\% of the available FSO backhaul capacity.
Bandwidth and transmit power are then allocated based on a weighted proportional-fair utility~\cite{kelly1998rate} under a common power spectral density constraint. The selected users are ranked in descending order of channel power gain and assigned weights \(1,2,\ldots,N\), where \(N\) is the number of selected users. The resulting closed-form allocation assigns larger resource shares to users with weaker channel gains. When necessary, the sub-6G delivered rates are proportionally scaled to satisfy the FSO backhaul constraint.

For both benchmarks, users failing to achieve \(R_{\min}\)
after resource allocation and any required backhaul-rate
scaling are classified as outage users and assigned zero
effective throughput, without further reassociation or
resource reallocation. Average per-user throughput is
computed over all \(U\) users, including outage users.

\subsubsection{Performance Comparison and Service-Mode Validation}

\begin{figure}[t]
    \centering
    \includegraphics[width=\linewidth]{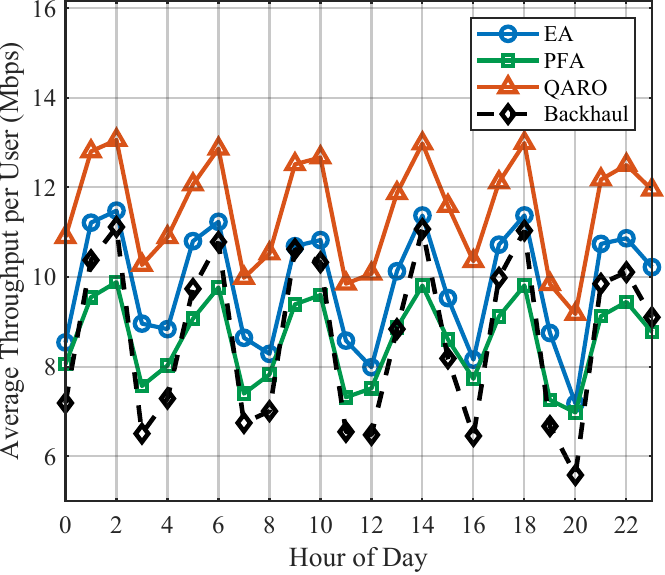}
    \caption{Average per-user throughput by hour of day under different
    schemes in January 2026, together with the normalized FSO
    backhaul-capacity reference.}
    \label{AverageThroughput}
\end{figure}

Fig.~\ref{AverageThroughput} compares the average
per-user throughput of the three schemes by hour of day.
For each hour, the results are averaged over all users,
all 31 days in January 2026, and the 50 Monte Carlo
realizations.
The dashed curve represents the selected FSO backhaul
capacity normalized by the total user population,
\(C_0/U\), averaged by hour of day over January 2026.
QARO consistently achieves the highest average per-user throughput
under varying backhaul conditions. EA achieves higher average per-user throughput than PFA
in the considered scenario. More importantly, the performance
advantage of QARO persists even when the available backhaul capacity
becomes limited, indicating that its gain is not confined to favorable
backhaul states. By combining prioritized QoS-feasible admission with
subsequent resource optimization, QARO can utilize the constrained
backhaul and access resources more effectively and thereby sustain
higher user throughput.

\begin{figure}[t]
    \centering
    \includegraphics[width=\linewidth]{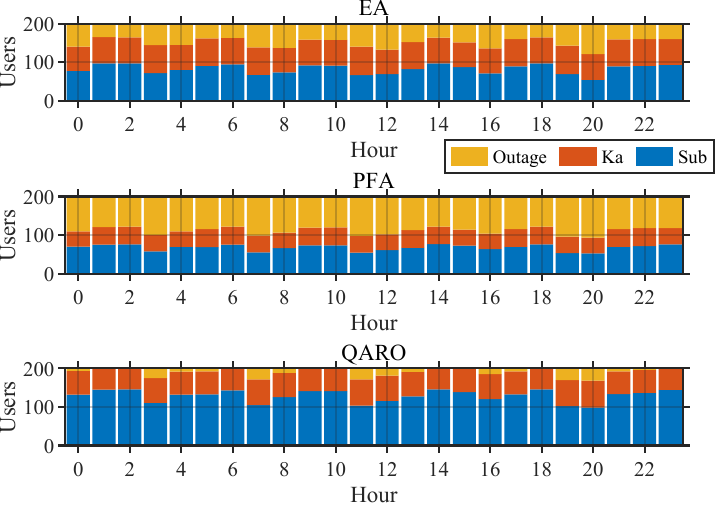}
    \caption{Hourly user-service composition on January 1, 2026.}
    \label{Association}
\end{figure}

Fig.~\ref{Association} further decomposes the user-service outcomes
over the selected 24-h period into sub-6G, Ka-band, and outage users. The number of users in each category is averaged over the 50 Monte Carlo realizations for each hourly slot. 
Here, an outage user is one whose delivered rate
falls below the required rate \(R_{\min}\). The three schemes exhibit clearly different
service compositions. QARO maintains a substantially smaller outage
population over most hours, while allocating the available sub-6G and
Ka-band resources to a larger number of users. Consequently, the total
number of users served by QARO remains close to the overall user
population during most of the considered period, indicating a more
effective utilization of the available backhaul and access resources
for QoS-constrained user service.

\begin{figure}[t]
    \centering
    \includegraphics[
        width=\linewidth,
        trim={125bp 270bp 135bp 284bp},
        clip
    ]{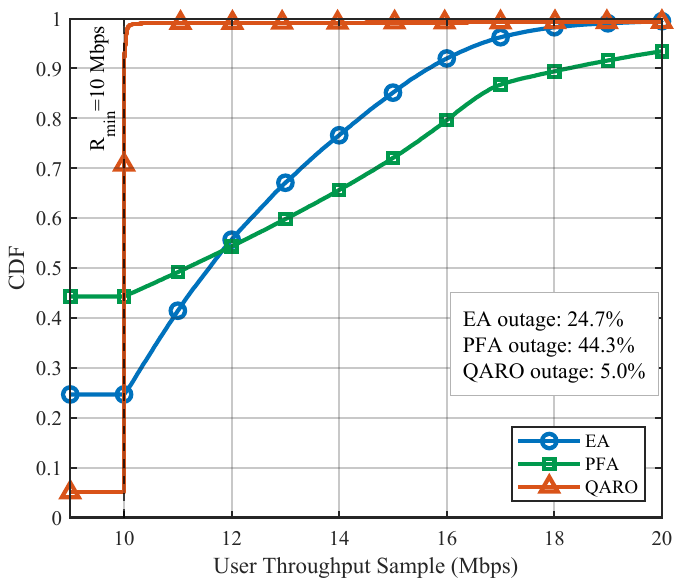}
    \caption{Empirical CDF of individual hourly user
    throughput samples under different schemes over
    January 2026.}
    \label{CDF}
\end{figure}

To complement the average-throughput comparison,
Fig.~\ref{CDF} presents the empirical cumulative
distribution function (CDF) of individual user
throughput samples collected across all 744 hourly
slots in January 2026 and the 50 Monte Carlo
realizations. Each scheme contributes a total of
7,440,000 user throughput samples to the empirical CDF. QARO achieves a user-service outage probability
of 5.0\%, compared with 24.7\% for EA and
44.3\% for PFA. The higher outage probability of PFA
indicates that fewer users contribute to the aggregate
delivered throughput, which helps explain its lower average
per-user throughput observed in Fig.~\ref{AverageThroughput}.
The pronounced concentration of QARO throughput samples
around \(R_{\min}\) reflects its admission policy, which
prioritizes the number of users satisfying the minimum-rate
requirement. Together with the average-throughput results
in Fig.~\ref{AverageThroughput}, these results demonstrate
the effectiveness of QARO in supporting QoS-constrained
user service while improving average throughput.

\subsubsection{System-Scale Analysis}

\begin{figure}[!t]
    \centering
    \subfloat[]{%
        \includegraphics[width=0.9\columnwidth,keepaspectratio]
        {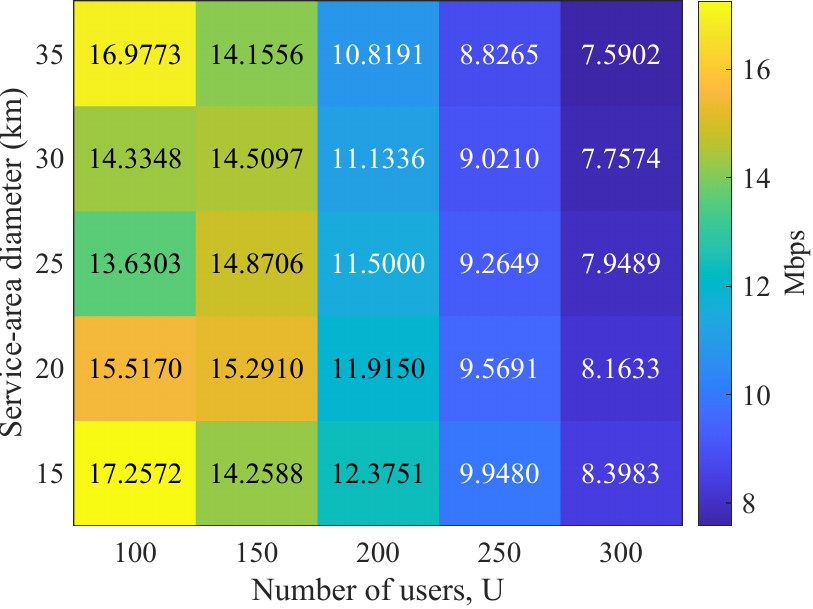}%
        \label{fig:scale_a}
    }\\
    \subfloat[]{%
        \includegraphics[width=0.9\columnwidth,keepaspectratio]
        {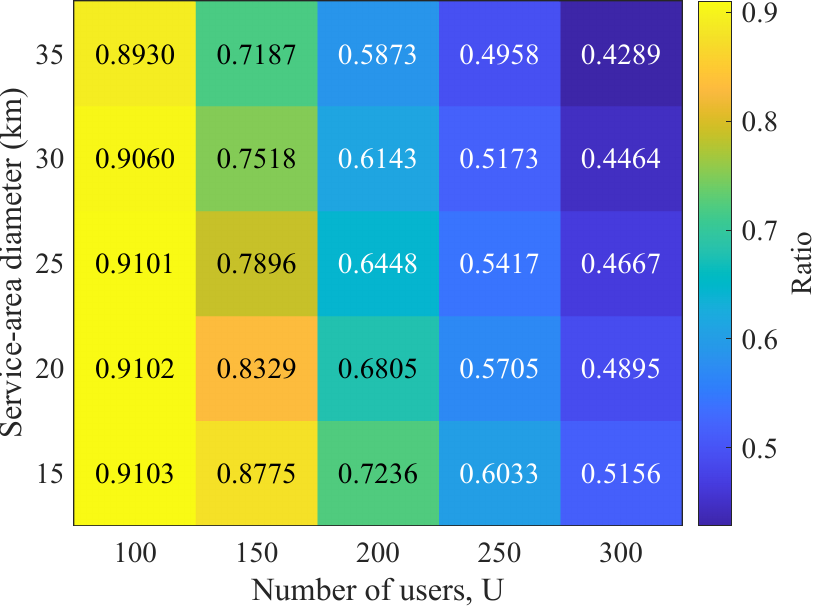}%
        \label{fig:scale_c}
    }
    \caption{QARO performance under different user populations
    and service-area diameters in January 2026:
    (a) mean per-user throughput and
    (b) mean sub-6G served-user ratio.}
    \label{fig:scale}
\end{figure}

We next examine how QARO performs as the user population
and service-area diameter vary, considering both the
average per-user throughput and the sub-6G served-user
ratio. The latter is defined as the fraction of the total
user population served through the primary sub-6G path. For each of the 25 combinations of user population and
service-area diameter, both performance metrics are
averaged over all 744 hourly slots in January 2026
and the 50 Monte Carlo realizations. The HAP deployment remains unchanged across all
considered system configurations. 
As shown in Fig.~\ref{fig:scale_a}, the average per-user
throughput generally decreases with increasing user
population due to intensified competition for finite
RF access resources and the limited FSO backhaul
capacity of the primary path. As the service area
expands, however, the average per-user throughput does
not necessarily decrease monotonically, since the
complementary Ka-band path may accommodate users
that can no longer be efficiently supported through
the primary sub-6G path.

Fig.~\ref{fig:scale_c} shows a clearer trend in the sub-6G served-user ratio.
For a fixed user population, the ratio generally decreases
as the service area expands. However, for $U=100$, the ratio
remains nearly constant over service-area diameters of
15--25~km, as the available RF resources are sufficient to
support almost all users permitted by the FSO backhaul
capacity, as characterized by \eqref{eq:qaro_sub_cardinality_bound}.
Distributing the same number of users over a wider area
generally increases their distances to the serving sub-6G
APs, which degrades the sub-6G link quality and reduces
the number of users that can be supported through the
primary FSO-backhauled sub-6G path.
The ratio also decreases as the user population increases,
since more users compete for the available sub-6G bandwidth
and power resources as well as the FSO backhaul capacity.
\section{Conclusion}

This paper investigated cloud-aware service provisioning in an
integrated SAG network combining FSO backhaul, primary terrestrial
sub-6G access, and complementary direct Ka-band satellite access. The
FSO backhaul selects among direct and RIS-assisted HAP-reflected routes
to determine the capacity available to the primary service path. The
HAP-diversity results show that increasing the number of HAPs improves
cloud-affected backhaul reliability through spatial route diversity,
although the incremental gain diminishes as the deployment grows and a
gap from the clear-sky reference remains.

Given the selected backhaul capacity, the proposed QARO framework applies a sequential gain-priority service policy. It first selects a maximum-cardinality QoS-feasible sub-6G set using channel-gain ordering, then maximizes Ka-band admission among the remaining eligible users. For the resulting fixed admission sets, bandwidth and power are jointly optimized to maximize aggregate delivered throughput.
QARO combines gain-ordered QoS-feasible admission with post-admission
resource optimization under the available access and backhaul
constraints. Compared with EA and PFA, QARO achieves higher throughput,
supports more users under the prioritized service policy, and reduces
user-service outage.

These results demonstrate the importance of explicitly accounting for
the time-varying FSO backhaul constraint when coordinating user
admission and resource allocation in integrated SAG networks. Future
work will extend the current regional framework toward global-scale
bidirectional SAG service, jointly considering uplink and downlink
connectivity across multiple geographic regions.

\bibliographystyle{IEEEtran}
\bibliography{Reference}

\end{document}